# Neural Architecture Search for In-memory Computing-based Deep Learning Accelerators

**Olga Krestinskaya[1], Mohammed E. Fouda[2], Kaoutar El Maghraoui[3], Abu Sebastian[4], Hadjer Benmeziane[4], Wei D. Lu[5], Mario Lanza[6], Hai Li[7], Fadi Kurdahi[8], Suhaib A. Fahmy[1], Ahmed Eltawil[1], and Khaled N. Salama[1]**

[1]Computer, Electrical and Mathematical Sciences and Engineering (CEMSE) Division, King Abdullah University of Science and Technology, Thuwal, Saudi Arabia
[2]Rain Neuromorphics Inc., San Francisco, CA, USA
[3]IBM T. J. Watson Research Center, Yorktown Heights, NY, USA
[4]IBM Research Europe, Ruschlikon, Switzerland
[5]Electrical Engineering and Computer Science Department, University of Michigan, Ann Arbor, MI, USA
[6]Physical Science and Engineering Division, King Abdullah University of Science and Technology, Thuwal, Saudi Arabia
[7]Electrical and Computer Engineering Department, Duke University, Durham, NC, USA
[8]Electrical Engineering and Computer Science Department, University of California at Irvine, Irvine, CA, USA

## ABSTRACT

The rapid growth of Artificial Intelligence (AI) and the increasing complexity of neural network models are driving demand for efficient hardware architectures that can address power- and resource-constrained deployments. In this context, the emergence of in-memory Computing (IMC) stands out as a promising technology. IMC devices, circuits, and architectures have seen significant development recently. However, the intricate nature of designing, implementing and deploying on such architectures necessitates a well-orchestrated hardware-software co-design toolchain. This toolchain must facilitate IMC-aware optimizations across the entire stack encompassing devices, circuits, chips, compilers, software, and neural network design. The complexity and sheer size of the design space involved renders manual optimizations impractical and challenging. To mitigate these challenges, Hardware-Aware Neural Architecture Search (HW-NAS) has emerged as a promising approach to accelerate the design of streamlined neural networks tailored for efficient deployment on IMC hardware. This paper presents an in-depth and comprehensive review of HW-NAS techniques with a special focus on IMC architectures. It illustrates the application of HW-NAS to the specific features of IMC hardware, and compares existing optimization frameworks. Furthermore, the paper highlights areas of ongoing research and pinpoints unresolved issues. It culminates by proposing a roadmap for the evolution of HW-NAS for IMC architectures.

## 1 Introduction

The proliferation of the Internet of Things (IoT) is fueling an unprecedented surge in data generation and advanced processing capabilities to cater to the intricate demands of various applications. However, challenges related to latency and privacy concerns are impeding the seamless transfer of IoT data to the cloud for processing. This challenge motivates the need to design and implement efficient hardware solutions, especially for rapidly developing Artificial Intelligence (AI) applications. Modern AI models are trained using machine learning and deep learning algorithms processed by GPU accelerators on the cloud[1]. However, high energy consumption, latency, and data privacy issues have increased the demand for developing efficient hardware for deep learning accelerators, especially for on-edge processing[2]. One of the most promising hardware architectures executing deep learning algorithms and neural networks at the edge is in-memory computing (IMC)[3]. This paradigm entails carrying out data processing directly within or in close proximity to the memory. Hence, this approach significantly reduces the cost related to data movement, leading to notable enhancements in both latency and energy efficiency concerning computation and data transfer operations[4-6].

Efficient and functional IMC architectures require optimization of design parameters across devices, circuits, architectures, and algorithms. The need for an effective hardware-software co-design toolchain to connect the software implementation of neural networks with IMC hardware design has been identified as a challenge[7]. Hardware-software co-design implies optimizations at each level of the design, which involves a large number of parameters and is difficult to perform manually. To address this challenge, Hardware-Aware Neural Architecture Search (HW-NAS) can be used to identify optimal neural network parameters while taking into account the underlying hardware characteristics. In certain instances, HW-NAS can optimize further the hardware parameters themselves.

The parameter space for state-of-the-art neural network models can easily reach the order of $10^{35}$ (ref.[8]), making it impossible to search for the optimal parameters manually. Traditional Neural Architecture Search (NAS) frameworks are efficient at automating the search for optimum network parameters[9], e.g. network layers, blocks, kernel sizes, etc. However, they do not consider hardware constraints nor can they optimize the parameters of the hardware itself.

HW-NAS extends conventional NAS by seamlessly integrating hardware parameters and characteristics, streamlining the efforts of hardware designers and software programmers alike[10]. HW-NAS can automate the optimization of neural network models given hardware constraints, such as energy, latency, silicon area, and memory size. Moreover, certain HW-NAS frameworks have the capability to optimize the parameters of the hardware architecture that are best suited for deploying a given neural network. HW-NAS can also help identify trade-offs between performance and other hardware parameters[11]. Conventional NAS frameworks, however, often incorporate operations that are not suited to IMC hardware and disregard inherent IMC hardware non-idealities such as noise or temporal drift within the search framework[12]. Additionally, the absence of established IMC NAS benchmarks compounds these challenges. To close these gaps, several HW-NAS frameworks for IMC architectures have been proposed in recent years[13-17], some of which support a joint search of neural network parameters and IMC hardware parameters. These IMC hardware parameters include crossbar size, Analog to Digital or Digital to Analog converters’ resolutions (ADC/DAC), buffer size, and device precision.

Existing NAS surveys focus on the software and algorithmic perspectives, discussing search approaches, optimization strategies, and search space configurations[18-20]. Review papers related to HW-NAS discuss hardware parameters relating to CPUs, GPUs, FPGAs, and traditional ASICs[9-11,20,21]. Multi-objective optimization and NAS for hardware-algorithm co-design for different types of hardware is discussed in ref.[20] including state-of-the-art HW-NAS frameworks and corresponding search spaces. Ref.[21] shows HW-NAS methods for FPGA-based designs. Ref.[9,11] present HW-NAS taxonomy and methods for deep learning applications implemented on different hardware architectures. Ref.[11] also discusses target hardware platforms and hardware metrics collection methods, and ref.[9] focuses on HW-NAS frameworks, tools and algorithms for different hardware platforms. In ref.[10], HW-NAS frameworks for different hardware platforms are presented and HW-NAS for IMC is briefly discussed in the context of resistive random access memories (RRAM) based architectures. However, an in-depth review of HW-NAS specifically for IMC, with consideration for its unique properties and the available hardware frameworks is not available.

This paper provides a comprehensive review of recent HW-NAS methods and frameworks focusing on IMC architectures. We focus on the IMC architecture search space for HW-NAS. We also compare existing frameworks and identify research challenges and open problems in this area. A roadmap for HW-NAS for IMC is outlined. Moreover, we provide recommendations and best practices for effective implementation of HW-NAS frameworks for IMC architectures. Finally, we show where HW-NAS stands in the context of IMC hardware-software co-design, highlighting the importance of incorporating IMC design optimizations into HW-NAS frameworks.

The paper is organized as follows. Section 2 focuses on the background of IMC devices and IMC architecture design aspects. Section 2.4 covers compression techniques for IMC hardware. Section 3 provides the basics of HW-NAS and reviews HW-NAS methods, problem formulation techniques, and search strategies. Section 4 presents a comparative study of state-of-the-art frameworks for HW-NAS for IMC architectures and related open problems. Section 5 focuses on the recommendations, design suggestions, and main takeaways. Finally, we conclude the paper in Section 6.

## 2 In-Memory Computing Background

In traditional von Neumann architectures (Fig. 1a), the energy cost of moving data between memory and the computing units is high. Processor parallelism can alleviate this to some extent by performing more operations per memory transfer, but the cost of data movement remains high[4]. Moreover, von Neumann architectures suffer from the memory wall problem, wherein the speed of processing has improved at a much faster rate than that of traditional memories like dynamic random access memory (DRAM), resulting in overall application performance being limited by memory bandwidth[4,22]. Power efficiency has also ceased scaling with technology node advances, resulting in stalled performance computational density gains[23].

One approach proposed to overcome the von Neumann bottleneck is In-Memory Computing (IMC), where data processing is performed within memory, by incorporating processing elements (Fig. 1b). This alleviates the cost of data movement and improves the latency and energy required for both computation and data transfer[4,24-26]. This work focuses on tiled architectures for IMC[27] based on crossbar array which can perform Multiply-Accumulate (MAC) or Matrix-Vector Multiplication (MVM) operations efficiently. Since MVMs constitute the vast majority of their associated operations, the tiled architecture is ideal for hardware realization of deep neural networks[28].

The detailed review of IMC devices and how they are used in a crossbar array are shown in ref. [4,29-32]. The survey on hardware accelerators with resistive memories for deep neural network applications is reported in ref. [33], while different aspects of circuit-level design and the main challenges of such accelerators are presented in ref. [34] and ref.[35]. The architecture perspective of processing in memory is discussed in ref.[36].

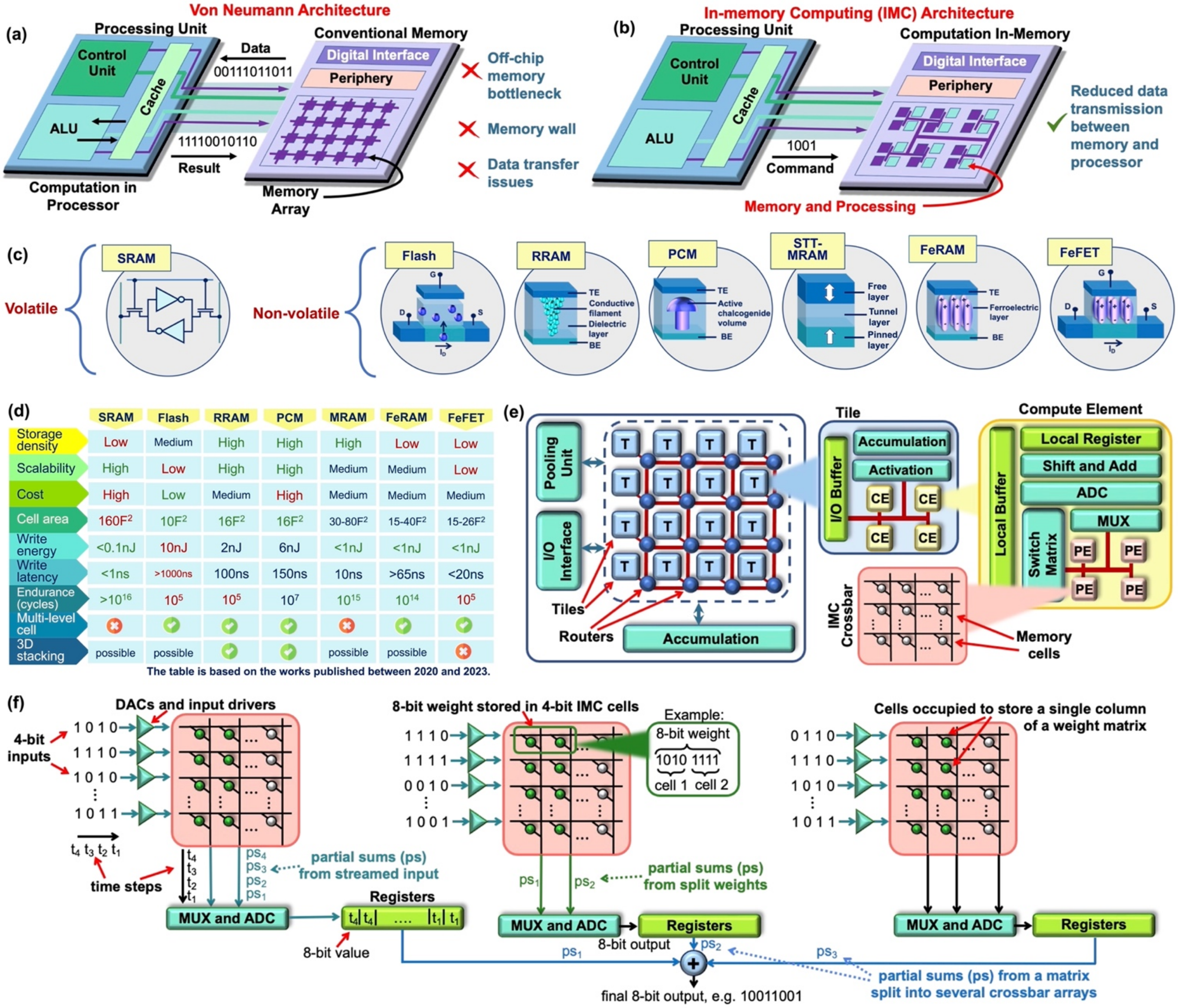

(d)

| | SRAM | Flash | RRAM | PCM | MRAM | FeRAM | FeFET |
|---|---|---|---|---|---|---|---|
| Storage density | Low | Medium | High | High | High | Low | Low |
| Scalability | High | Low | High | High | Medium | Medium | Low |
| Cost | High | Low | Medium | High | Medium | Medium | Medium |
| Cell area | $160F^2$ | $10F^2$ | $16F^2$ | $16F^2$ | $30\text{-}80F^2$ | $15\text{-}40F^2$ | $15\text{-}26F^2$ |
| Write energy | <0.1nJ | 10nJ | 2nJ | 6nJ | <1nJ | <1nJ | <1nJ |
| Write latency | <1ns | >1000ns | 100ns | 150ns | 10ns | >65ns | <20ns |
| Endurance (cycles) | $>10^{16}$ | $10^5$ | $10^5$ | $10^7$ | $10^{15}$ | $10^{14}$ | $10^5$ |
| Multi-level cell | ✗ | ✓ | ✓ | ✓ | ✗ | ✓ | ✓ |
| 3D stacking | possible | possible | ✓ | ✓ | possible | possible | ✗ |

The table is based on the works published between 2020 and 2023.

**Figure 1.** (a, b) Comparison between traditional von Neumann architectures (Adapted with permission from Ref. [4]) (a), where data is moved between processor and memory to perform any computation, and IMC-based processing (b), which performs computations inside the memory reducing data transmission costs. (c) Potential devices for IMC (Adapted with permission from Ref. [4] and Ref.[29]) and (d) comparison of qualities and performance[4,29,41,42,131-133]. (e) Typical mixed-signal IMC architecture, where the tiles are connected through NoC with routers (Adapted with permission from Ref.[50]). Each tile consists of Compute Elements (CEs), which comprise Processing Elements (PEs) and peripheral circuits. PEs are crossbars with IMC devices [47,48,50]. (f) Example of 8-bit weight matrix split into 3 crossbar tiles with 4-bit (16-level) devices and multiplied by 4-bit input vector streamed as 1-bit inputs in four time steps.

## 2.1 In-Memory Computing Devices and Technologies

IMC can be built using charge-based memories, such as static random access memory (SRAM), and Flash memories; and resistance-based memories, such as resistive random access memories (RRAM), phase change memories (PCM), magnetoresistive random access memories (MRAM), ferroelectric random access memories (FeRAM), and ferroelectric field-effect transistors (FeFETs)[4].

Figure 1c illustrates the structure of memory cells for IMC architectures implemented using different devices. The important criteria used to select devices for IMC architectures are access speed for read and write operations, endurance, scalability, cell area, and cost. In most IMC architectures, memories are organized in a 2D array, while 3D integration and 3D stacking can offer higher storage density.

### 2.1.1 Volatile Memories

The most common volatile memory devices for IMC architectures are SRAMs. SRAM is a charge-based memory typically consisting of two inverters connected back-to-back. The cell configuration of SRAM can vary[37,38]. Fig. 1c illustrates a conventional 6T SRAM cell. The output of one inverter is applied as the input of the other, which freezes the state of the cell at logic 0 or logic 1. Two additional field-effect transistors (FETs) are used as the selectors. The memory in SRAM is held in the charge confined in FET channels and gate insulators; therefore, SRAM needs a constant power supply to preserve stored information[4]. To implement the MVM operation, the weight matrix in binary format is stored in SRAM cells, and the binary vector is applied to the word lines. Analog MVM output is read from the "read" bit lines either in parallel or row-by-row depending on the SRAM configuration[37,38]. The other volatile memory for IMC is dynamic random access memory (DRAM); however, DRAM-based architectures are mostly used for simple logic rather than implementation of full neural network accelerators[39].

### 2.1.2 Non-Volatile Memories

Non-volatile memories include flash memories, RRAM, PCM, MRAM, FeRAM, and FeFET memories. In flash memories, the charge storage node is coupled with a FET, and its storage mechanism is based on the charge stored in the floating gate or charge trapping layer[4]. The amount of charge corresponds to a channel conductance used in IMC[29]. There are two types of flash memories: NAND flash and NOR flash. In NOR flash, every memory cell is connected to the bit-line. In NAND flash, the memory cells are connected in series and share a single connection to the bit-line[4]. The advantages of flash memories are low cost and relatively low cell area. However, flash memories have low endurance, high write energy, and latency, and are difficult to scale[4]. To implement the MVM operations, the weight matrix bits are stored in flash memory cells, and the inputs are applied to word lines in parallel. Analog MVM output is accumulated from a bit line[40].

RRAM is a resistance-based memory based on a metal-insulator-metal stack. The top electrode (TE) and bottom electrode (BE) are metal layers sandwiching an insulating metal-oxide layer in the middle[29]. The resistive switching occurs with the creation or disruption of conductive filaments, similar to a reversible dielectric soft breakdown (Fig. 1c). Low resistance state (LRS) corresponds to the conductive filament’s bridging between two metal layers formed by set operation[4]. The conductive filament can be reduced by reset operation leading to a high resistance state (HRS)[29]. RRAM has a simple structure allowing high-density storage and scalability. Moreover, versatile materials for RRAM are available, which ensures different structures and behaviors. However, the main issues of RRAM are intrinsic variability, device failures, and low endurance. Even though the most recent commercial RRAM devices reach the endurance of $10^6$ write cycles[41], this is still significantly lower than SRAM, DRAM, MRAM, and FeRAM (Fig. 1d). In addition, an initial forming via soft breakdown operation is required and may cause a modification of the material composition or an increase in the defect concentration[29,42]. This may lead to readout errors and performance drop. RRAM uses materials that are common in semiconductor manufacturing, which simplifies integration with CMOS circuits[4]. To perform MVM operation, the weight matrix bits are stored in RRAM cells, inputs are applied to crossbar rows (equivalent to word lines) in parallel, and analog MVM operation outputs are accumulated from crossbar columns (equivalent to bit lines).

PCM uses phase-change materials (GeTe, GeSbTe) that switch between insulating amorphous (insulating) and crystalline (conductive) phases by Joule heating. To do so, the bottom electrode is connected to a vertical via that serves as heater and the ”mushroom” shape of an active chalcogenide volume (amorphous region) in Fig. 1c corresponds to a high resistance state (HRS). LRS is obtained by crystallizing the amorphous region[4]. As PCM relies on bulk properties of the active material, it allows a large resistance window and multi-level storage[29]. PCM is a mature technology and has good performance. The main drawbacks are reliability issues and resistance drift[29,42], and its fabrication is a bit more complex and its footprint is larger than for RRAM. Bit storage and MVM operation in PCM cells are the same as in RRAM.

MRAM consists of a magnetic tunnel junction structure with two ferromagnetic metal layers: a free layer and a pinned layer. The free layer is changing during the operation, while in the pinned layer the magnetic polarization is fixed[4]. LRS and HRS are obtained due to tunnel magnetoresistive effect depending on the parallel or antiparallel condition of the ferromagnetic polarizations in the free and pinned layers. Spin transfer torque MRAM (STT-MRAM) is one of the most high-performing MRAM technologies. MRAM has high write speed, fast switching, and high endurance. However, the resistance window in MRAM is limited[29]. Bit storage and MVM operation in MRAM cells are the same as in RRAM.

FeRAM relies on ferroelectric materials, where electrostatic polarization is reversed by applying an external electric field. Ferroelectric tunnel junction (FTJ) converts ferroelectric polarization to the resistance signal. FTJ can be programmed by applying voltage pulses[29]. FeRAM-based bit storage and MVM computation is based on the same crossbar array based principle as RRAM[43]. In FeFET, the threshold voltage is varied by remnant polarization in a ferroelectric gate-insulating layer. FeFET can be used in NAND architecture[29]. FeFET is a low-power, high-performance device; however, it faces reliability issues and parasitic effects[42]. FeFETs are three-terminal devices. To implement MVM operation, the weight matrix bits are stored in FeFET cells, inputs are applied to word lines, and outputs are accumulated from a bit line[44].

Overall, the most common and scalable memory devices for IMC architectures are SRAMs, RRAMs, and PCMs[45]. Also, flash array-based IMC accelerators also show promising results for neural networks and machine learning applications[46]. The other possible IMC devices include spin-torque (SOT) MRAM, electrochemical RAM (ECRAM) and memtransistor[29].

However, they are less common for IMC operations, mainly due to lower performance, higher footprint and/or more complex fabrication process.

## 2.2 Conventional IMC Architectures for Neural Networks

Typical IMC architecture shown in shown in Fig. 1e has several layers of hierarchy[33,47-50]. The architecture consists of several tiles typically connected through a network-on-chip (NoC) including routers to transmit the signal between the tiles. The weight matrix of a neural network can be stored inside a single tile or shared between several tiles. This layer also includes peripheral and interface circuits, e.g. global accumulation unit, pooling unit, input/output interface circuits, etc. A tile consists of several compute elements (CEs)[48], also called MAC units or MVM units[47,49], and peripheral circuits including accumulation and activation units. Each CE contains several crossbar arrays (processing elements (PEs)) and processing circuits, including multiplexers (MUX) shared by several crossbar columns, shift-and-add circuits, ADC, local registers and control circuits.

A crossbar array contains memory cells with one or more devices depending on IMC memory type used in the design. Some device technologies like RRAM and PCM use a device in series with a switching element to mitigate sneak path currents from cell to cell (which would result in false cell programming/reading) and limit the current in LRS (to avoid damage and improve variability and endurance). This device can be: (i) a two-terminal threshold-switching selector located on above/below of the resistance-based memory (namely 1S1R); and (ii) a CMOS transistor (namely 1T1R), although that typically increases the size of each cell (the resistance-based memory is integrated on the via that comes from the drain/source of the transistor)[30]. State-of-the-art IMC architectures include ISAAC[47], PUMA/PANTHER[49,51], TIMELY[52], RIMAC[53], PIMCA[54], HERMES[45], SAMBA[55], etc. ISAAC[47] is a pipelined IMC accelerator with eDRAM buffers banks to store intermediate outputs of the pipeline stages. PUMA[51] is a programmable 8-core accelerator with a specialized Instruction Set Architecture (ISA) and compiler supporting complex workloads. PANTHER[49] is an extension of PUMA architecture supporting efficient training for RRAM-based IMC architectures. TIMELY[52] adopts analog local buffers inside the crossbar arrays to improve data locality and time-domain interfaces to improve energy efficiency. RIMAC[53] is an ADC/DAC-free IMC accelerator with analog cache and computation modules. PIMCA[54] is a capacitive-coupling-based SRAM IMC accelerator with a flexible single-instruction-multiple-data (SIMD) processor for non-MVM operations. A 64-core fabricated inference accelerator, HERMES[45], is based on fully parallel analog IMC computations for MVM and digital units for non-MVM operations. SAMBA[55] is a sparsity-aware RRAM-based IMC accelerator with load balancing and optimized scheduling.

In addition to hierarchical architectures, the architecture combining spatially distributed distributed analog IMC tiles and heterogeneous digital compute cores is also promising[56]. Such architecture based on 2D-mesh interconnect presented in ref.[56] is highly programmable and supports wise range of workloads (mapping and pipelining). TAICHI is the other tiled RRAM-based accelerator with mesh interconnect, local arithmetic units and global co-processor targeting reconfigurability and efficiency[57].

Furthermore, several fabricated IMC macros have been demonstrated recently[45,46,58-62]. NeuRRAM[58] is a reconfigurable 48-core RRAM-based IMC chip suitable for various applications. In ref.[59] and ref.[63], an 8-core RRAM-based IMC macro is shown. PCM-based fabricated 8-core chip is shown in ref.[60]. Flash memory-based pipelined 76-core chip with analog compute engine tiles is proposed in ref.[46]. SRAM-based mixed-signal 16-core IMC accelerator with configurable on-chip network, flexible dataflow and scalable cores is shown in ref.[61]. MRAM-based IMC core with the readout circuits is demonstrated in ref.[62].

## 2.3 Weight mapping and compute precision

The concept of partial sums in IMC architectures applies in three different cases: (1) when a large weight matrix does not fit into a single crossbar array, (2) when high-precision weights are mapped to low-precision crossbar cells, and (3) when high precision inputs are streamed to the crossbar sequentially[64]. The example of these three cases is shown in Fig. 1f. The size of weight matrices in a software implementation of a neural network can easily reach more than $1000 \times 1000$ weights. Implementing such a large array in hardware would entail parasitic effects and sneak path current issues. Therefore, a large weight matrix is usually divided to fit into several crossbar tiles of size $128 \times 128$ or $256 \times 256$. To calculate the final value of the MAC operation, the partial sums from different crossbar tiles are added together[65].

A strategy of mapping high-precision weights to low-precision cells is called bit-slicing. The $B$-bit weights are mapped to $N$ crossbar cells with $N_w = B/N$ precision. Bit slicing allows implementation of robust architectures with non-ideal RRAM devices[66]. In most cases, bit slices representing a weight are distributed across multiple crossbars or several columns in a single crossbar, and partial sums from each crossbar are shifted and added together[66,67]. The streaming of high-precision inputs to a crossbar sequentially over time via low-bit DACs is called input slicing[67]. The partial sums obtained in several time cycles are summed together to obtain the final result.

Partial sums require ADCs to convert the partial sums from each crossbar to the digital domain before adding these partial sums together[67]. The calculation of partial sums results in an overhead due to the ADCs[64]. The area cost of ADCs increases exponentially with resolution[67]. The ADC resolution ($r_{ADC}$) required to represent all MAC outputs depends on the number of rows in a crossbar, $i$, the resolution of the DAC, $r_{DAC}$, and resolution of the weights, $r_w$,[65]:

$$r_{ADC} = \left\lceil \log_2\left((2^{r_{DAC}} - 1) \times (2^{r_W} - 1) \times i\right) \right\rceil, \tag{1}$$

where $\lceil \cdot \rceil$ is the ceil function. ADCs can consume up to 90% of the energy and area of a compute element[49]. To reduce energy consumption and on-chip area, a single time-multiplexed ADC per crossbar can be used[67]. Also, approximate computing with low precision ADCs[7], or analog domain computation can be used[64,68].

In IMC architectures with non-volatile memory devices, compute precision is also affected by non-idealities, including device-to-device variability, circuit non-linearity, and conductance variation with time[69,70]. Such degradation of compute precision can be predicted and mitigated using hardware-aware training methods leading to robust IMC hardware designs[69,71]. The accuracy degradation caused by device non-idealities can also be improved by periodically calibrating batch normalization parameters during the inference[70]. Overall, it is necessary to conduct a comprehensive analysis of noise effects when designing IMC hardware and include non-idealities mitigation and compensation techniques as a part of the design.

## 2.4 Model Compression for IMC Architectures

Model compression techniques used for neural network optimization, such as quantization and pruning[72], can also be applied in implementations on IMC architectures to reduce hardware costs. It is too expensive to deploy full-precision neural network weights to IMC devices[66], so quantization is often used, reducing occupied memory, data transmission, and computation latency[67]. Network pruning, which removes unnecessary neural network weights or groups of weights, can also reduce energy and latency[73].

### *2.4.1 Quantization for IMC Architectures*

Quantization methods are divided into uniform and non-uniform[74]. In uniform quantization, the quantization intervals are equally distributed across the quantized range[64]. An example of non-uniform quantization is logarithmic quantization, e.g. the power-of-two method[75] usually used for SRAM-based IMC hardware or RRAM-based binarized IMC architectures. More complex quantized weight representation are discussed in ref.[76,77], where bit-level sparsity is used to increase the number of zeros in the bit representation of weights and activations to improve energy efficiency in MAC operation during quantization. Most quantization-related RRAM-based architectures focus on fixed precision quantization with a uniform quantizer[66].

More recent work focuses on mixed precision quantization, where different quantization configurations are chosen for different layers[67,78,79]. This is effective since different neural network layers and different convolution filters have different sensitivity to quantization[66], and contribute differently to overall accuracy[80]. Flexible word length quantization improves compression and reduces accuracy loss compared to uniform quantization[81].

In IMC architectures, quantization is performed by either changing the number of crossbar cells per weight or the number of bits per crossbar cell. Analog weight storage ($\geq 2$ bits per cell) allows for higher effective cell density (bits/$mm^2$) leading to higher storage density[45]. However, increasing the number of bits per cell increases the effect of RRAM non-idealities and variabilities. ADC precision, and hence overhead, also increases with the precision of crossbar weights[67].

### *2.4.2 Pruning in IMC Architectures*

Pruning is divided into unstructured and structured pruning. In unstructured pruning, the individual connections (weights) are removed at a fine granularity. Structured pruning implies coarse-grained pruning of groups of weights, e.g. kernel or channel pruning[73,82]. In IMC hardware, weight pruning (usually unstructured pruning of individual weights) disconnects unnecessary crossbar cells leading to sparse neural network hardware implementation. Structured pruning is implemented by removing/disconnecting whole rows or columns of the crossbar array and corresponding peripheral circuits.

Sparsity due to unstructured pruning in IMC architectures can improve energy efficiency and throughput, however, it can lead to unnecessary computation overhead, difficulty in parallelising processing, and low hardware utilization. Meanwhile, mapping structured row-wise or column-wise pruning to IMC architecture leads to higher crossbar utilization than unstructured pruning[73]. In ref.[73], structured pruning is illustrated, incorporating several rounds of weight grouping, determining the importance of these groups, and fine-tuning to reach a desired compression ratio. This is followed by fine-grained row-wise pruning taking advantage of ADC sharing.

Most work on RRAM-based neural network pruning uses heuristics or rules to prune network weights, which can sometimes prune non-trivial weights and preserve trivial weights leading to sub-optimal solutions. Also, hardware constraints and hardware feedback are not always considered in RRAM-based network pruning[83].

# 3 Hardware-Aware Neural Architecture Search (HW-NAS)

An overview of the Hardware-Aware Neural Architecture Search (HW-NAS) process is shown in Fig. 2a. Neural network parameters, hardware parameters, and hardware constraints form a search space (also including a hardware search space in some cases). Optimal neural network designs and optimal hardware parameters are searched for within this space using a search strategy (algorithm or heuristic). Problem formulation methods are used to define an objective function for the search and a method to incorporate optimization constraints. Some frameworks search only for optimum neural network designs considering hardware constraints. Performance is evaluated based on performance metrics and hardware metrics. To evaluate hardware performance, various hardware cost estimation methods can be used. This section discusses the basic concepts in HW-NAS (Section 3.1), problem formulation (Section 3.2), search algorithms (Section 3.3), and differences in hardware cost estimation methods (Section 3.4). Additional HW-NAS features and optimization techniques are shown in Section 3.5.

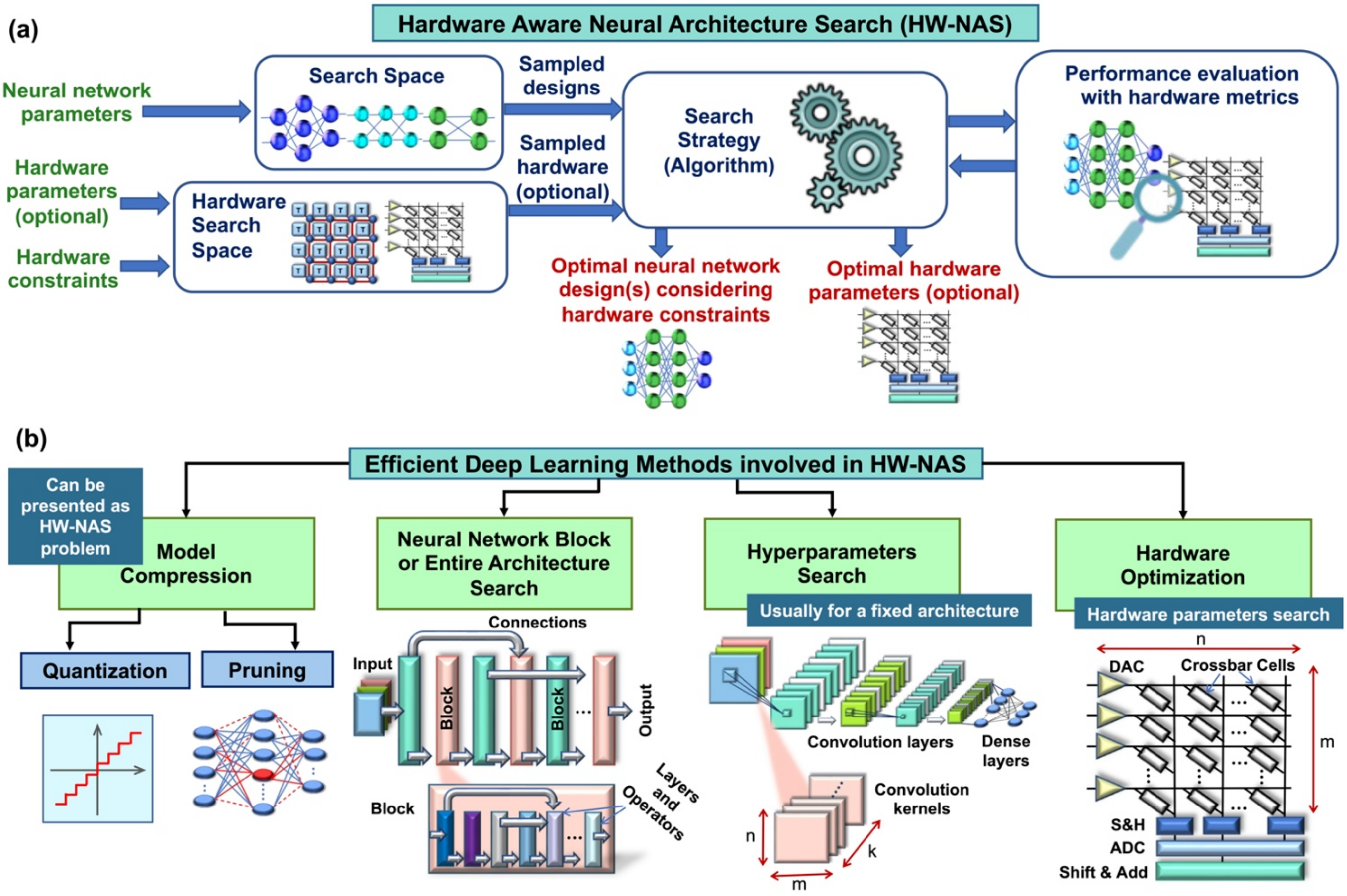

**Figure 2.** (a) Overview of Hardware-Aware Neural Architecture Search (HW-NAS). (b) Efficient Deep Learning Techniques for Design Space Exploration involved in HW-NAS.

## HW-NAS Basics

### *3.1.1 Overview*

HW-NAS for IMC incorporates four efficient deep learning methods for Design Space Exploration shown in Fig. 2b: model compression, neural network model search, hyperparameter search, and hardware optimization. Model compression techniques, such as quantization and pruning, can be viewed as HW-NAS problems, and are often included in HW-NAS flows[9]. Neural network model search implies searching for neural network layers and corresponding operations, as well as the connections[84,85] between them. Hyperparameter search includes searching for the optimized parameters for a fixed network, e.g. number of filters in a convolution layer or the kernel size[9]. Hardware optimization includes optimization of hardware components, e.g. tiling parameters, buffer sizes, and the other parameters included in the hardware search space. For IMC architectures, hardware optimization may include crossbar-related parameters, such as ADC/DAC precision, crossbar size, etc., which can have a significant effect on the performance of the architecture[15,86].

### *3.1.2 Search Space*

The Search Space in HW-NAS refers to the set of network operations and hyperparameters searched to optimize the network and hardware architecture. The search space can be fixed or hardware-aware[11]. In a fixed search space, neural network operations are designed manually without considering the hardware. In hardware-aware search, the inter-layer and intra-layer operations in the network are adapted depending on the hardware.

From the perspective of the search parameters, the search space can be divided into the neural network search space and hardware architecture search space[9]. The first covers the selection of neural network operations, blocks, layers, and the connections between them. The second considers the hardware design, e.g. IP core reuse on FPGA, quantization schemes, tiling, selection of buffer sizes, etc. The hardware architecture search space either depends on hardware platform configurations or pre-defined templates for different operations to optimize certain hardware parameters[9].

For IMC architectures, the search space should be extended to include specific hardware-related details, e.g. crossbar size and precision of the converters. This is discussed in Section 4.1.

#### *3.1.3 Hardware Constraints*

Depending on the HW-NAS objectives, frameworks can optimize a specific neural network or set of network models for a specific or multiple hardware architectures[11]. Depending on the target hardware, hardware constraints can vary. Hardware constraints can be categorized into implicit constraints and explicit constraints. Implicit constraints are those that do not describe desired hardware metrics directly but affect them implicitly, e.g. bits per operation. Explicit constraints are the evaluated metrics related to hardware deployment, including energy consumption, latency, on-chip area, memory, and available hardware blocks. Typical constraints for IMC architectures include energy consumption, latency, and the amount of available resources, e.g. crossbar tiles on a chip.

### 3.2 Problem Formulation in HW-NAS

A problem formulation in HW-NAS defines the objective function, optimization constraints, and how the problem is formulated. The problem formulation method is selected based on the target output and available information about hardware resources. For example, the HW-NAS target can be either a single architecture with optimized performance and hardware parameters or a set of architectures optimizing hardware parameters with a certain priority. HW-NAS problem formulation is divided into single-objective and multi-objective optimization. The methods are summarized in Fig. 3 along with their mathematical formulation.

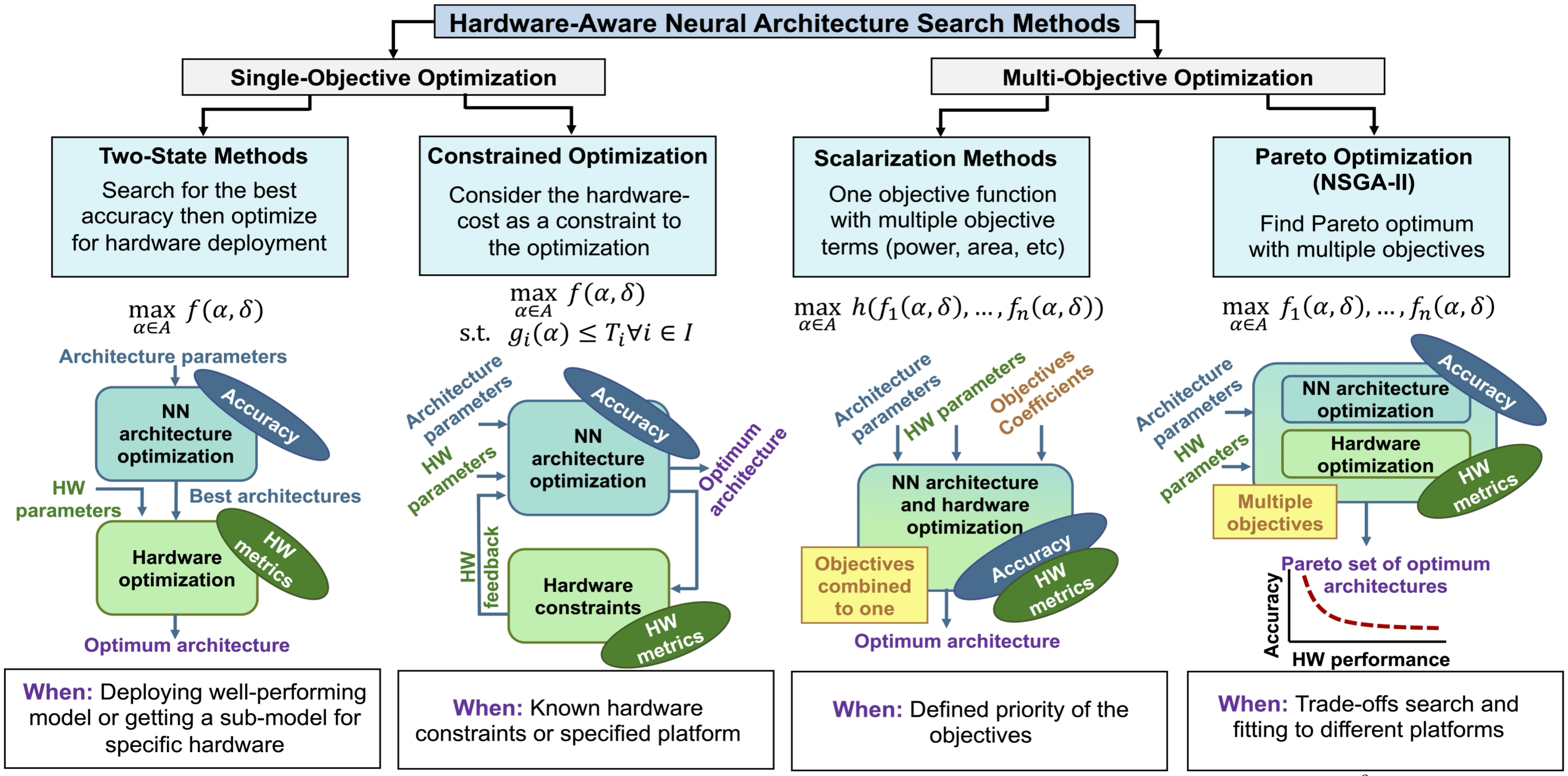

**Figure 3.** Problem formulation in HW-NAS (the classification of HW-NAS methods is originally presented in ref.[9]).These methods search for a neural network model $\alpha$ from the search space $A$ that maximizes a performance metric $f$ or several performance metrics $f_n$ for a dataset $\sigma$. A hardware constraint $g_i$ with a threshold $T_i$ from a set of hardware constraints $I$ is used in constrained optimization. A combination of several performance metrics is denoted as $h()$, which can represent weighted summation, weighted exponential sum, or weighted product (adapted with permission from Ref.[9]).

#### *3.2.1 Single-Objective Optimization*

These methods are categorized into Two-Stage Methods and Constrained Optimization[9].

**Two-Stage methods** In two-stage optimization, HW-NAS is designed to select a set of well-performing high-accuracy network models as a first step, and then perform hardware optimization and select the most hardware-efficient design. It is useful to transform well-performing neural networks for implementation on different hardware platforms, or optimizing networks for a specific hardware platform in the second stage of the optimization. Hardware constraints are included in the second stage of HW-NAS. The drawback of such methods is that the selected network models in the first stage tend to be large to maximize accuracy and may not always fit the hardware constraints of a specific platform.

**Constrained Optimization** In constrained optimization, hardware parameters are considered when searching for a neural network model. This allows filtering out of network models that do not fit within hardware constraints during the search process speeding up HW-NAS. The challenge of constrained optimization is the difficulty of including hardware constraints directly in the search algorithms, especially in gradient-based methods or RL. Therefore, the problem is often transformed into an unconstrained optimization including the hardware constraints in the objective function[87].

### *3.2.2 Multi-Objective Optimization*

These methods are categorized into Scalarization Methods and Pareto Optimization typically using the NSGA-II algorithm[9].

**Scalarization Methods** This is a multi-objective optimization method when several objective functions are combined via weighted summation, weighted exponential sum, or weighted product to set up the significance of the objective term. This is useful to set the priority for certain objective terms while not ignoring others and modifying this weighting based on requirements. During a search, the weights are usually fixed and multiple runs are required to find the Pareto optimal set or to get a “truly” optimum network model. Therefore, speed is slow and depends on the number of search iterations with different weights.

**Pareto Optimization/NSGA-II** In this optimization method, a set of Pareto optimal neural network models is searched. This can be implemented with the evolutionary algorithm NSGA-II[9], where the problem is formulated as a linear combination of different objective functions. This approach is useful to find trade-offs between performance, accuracy, and hardware metrics, especially when searching for the optimal network model for different hardware platforms. Search speed is relatively slow compared to the aforementioned methods, as the whole set of network models on the Pareto curve is searched.

## 3.3 Search Strategies: Algorithms for HW-NAS

After defining a problem formulation method, a search algorithm should be selected. The search algorithm is a core component of NAS, and defines the flow of parameters search. There are three main optimization algorithms used for HW-NAS: Reinforcement Learning (RL), Evolutionary Algorithms (EA), and gradient-based methods including Differential Search (DS). Less common algorithms include Random Search and Bayesian Optimization (BO). The search algorithm is independent of the problem formulation methods in Fig. 3. For example, two different search algorithms can be used in a two-stage problem formulation method in different optimization stages, which can be referred to as a hybrid approach[9]. Constrained optimization and scalarization method-based problem formulation can be combined with most search strategies, e.g. RL, EA, or BO. DS is easier to apply for differentiable parameters search, e.g. in the first stage of two-state methods when optimizing the neural network model parameters, while using any other algorithm (RL or EA) to optimize the hardware or fine-tuning the model to fit hardware constraints as shown in ref.[8]. Pareto optimization problems are mainly addressed by EA approaches in the literature, such as NSGA-II[88]; however, the Pareto optimal set can also be found using other methods.

Figure 4 summarizes different search strategies and compares their performance parameters and computation and resource requirements of the algorithms. In Figure 4, scalability refers to how scalable is the algorithm when the search space grows. Computational demand and memory requirements refer to the resources required to run the algorithm. The scalability of each algorithm in terms of memory consumption depends on the specific algorithm and may vary within the same subset of the methods.

**Reinforcement Learning** In RL-based NAS search, an agent interacts with the environment and learns the best policy to take an action using a trial-and-error approach. The environment is modeled with a Markov Decision Process[67]. The algorithm aims to maximize the reward function. The main drawback of RL is slow search speed and high computational cost. Application of RL for RRAM-based architecture search is presented in ref.[67]. In ref.[80], RL is used to find the best performing network models considering the optimization of hardware resource utilization in an RRAM-based architecture. In ref.[89] and ref.[83], RL-based automated weight pruning for RRAM-based crossbars is presented.

**Evolutionary Algorithms** One of the most well-known evolutionary algorithms is the Genetic Algorithm (GA), which is used in several HW-NAS frameworks[9]. EA starts by initializing a population of networks with a random combination of parameters to start the search. Then, the performance of the networks is evaluated and scored based on an objective function (also called the fitness function). The best-performing networks are used in a mutation and crossover process, where the parameters of these networks are mixed and some of the parameters are randomly changed to new ones to create a new population. The process is repeated starting from evaluation for several iterations called generations until convergence to a set of well-performing network models. Examples of applying genetic algorithms for quantization in the IMC architectures are shown in ref.[81] and ref.[90].

**Differentiable NAS/Gradient-Based Methods** Compared to the other methods, gradient-based methods and Differentiable Search (DS) use the one-shot NAS approach and weight sharing in a super-network (an over-parametrized network[91]). The one-shot approach combines all possible neural network models with different parameters in a single super-network using a weight-sharing technique. Compared to RL and EA methods, where the evaluated networks are randomly sampled at the beginning of a search from the existing parameters, the weights in a super-network in gradient-based methods are trained at the same time as the search is performed. After training, the super-network is pruned to eliminate inefficient connections and blocks creating a single optimum network. DS is the only scalable approach with a differentiable search space, where the search space does not grow exponentially with the increased number of searched hyperparameters. This approach is faster than other methods, as it does not require the training of every single neural network model, and therefore has low computational demand. However, DS has high memory requirements for storing an over-parameterized network. An example of differentiable NAS applied to RRAM-based architecture is CMQ[66]. The super-network search can be also performed by EA or BO methods, which are also suitable for the discrete search space[8].

**Other Methods** Other methods in HW-NAS, while not as prominent as some previously discussed techniques, still play a significant role. These include Random Search, Bayesian Optimization (BO), multi-armed bandit approach and simulated annealing[9,92-95]. Among these, BO[93] is particularly noteworthy. This strategy excels in managing complex search spaces by constructing and iteratively refining a probabilistic model of the objective function. It effectively balances exploration of new architectures and exploitation of known effective configurations. This makes BO a strong contender for optimizing hyperparameters within a set macro-architecture of a neural network. However, it is important to note that the search speed of BO is relatively slow, comparable to that of RL methods. Complementing BO, other strategies like Random Search[94], the multi-armed bandit approach[95], and simulated annealing[92] also contribute significantly to the field. Random Search, with its simplicity and unpredictability, offers a baseline performance metric, while can be effective in certain high-dimensional search spaces. The multi-armed bandit approach, adept at efficiently navigating decisions under uncertainty, and simulated annealing, inspired by metallurgical cooling processes, both provide unique mechanisms for exploring the search space. These methods, though not as prominent as BO, are valuable for their distinctive ways of handling search space complexities and often find use in scenarios where more advanced techniques may not be as suitable or necessary.

## 3.4 Hardware Cost Estimation Methods

A major factor in HW-NAS is the estimation methods for hardware performance. There are four different methods for evaluation of a hardware cost: real-time estimation, Look-Up Table (LUT) based methods, analytical estimation, and prediction models. These methods are summarized and compared in Fig. 5.

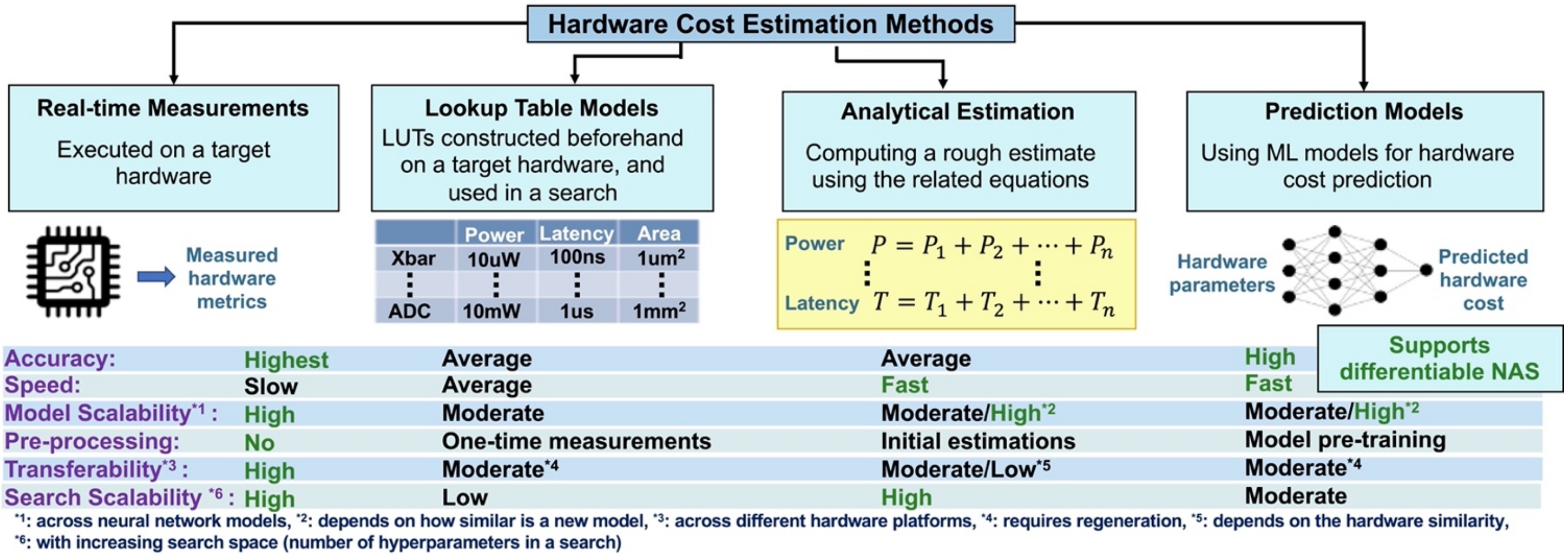

**Figure 5.** Hardware cost estimation methods for HW-NAS (the taxonomy of the methods is adapted with permission from ref.[9]).

### *3.4.1 Real-time measurements-based methods*

The hardware evaluation is performed directly on target hardware in real-time. In FPGA-based or micro-controller-based designs, this implies the deployment of the network model to real or simulated hardware[9]. For IMC architectures, this can be performed directly on IMC chip or using circuit-level simulations like SPICE, which is difficult to automate. This method ensures highly accurate performance estimation and also scalable for different models and across different hardware platforms, however, it is slow, inefficient, and not practical.

#### *3.4.2 LUT-based methods*

Such methods involve the evaluation of hardware metrics for every possible hardware parameter separately and storing it in a large LUT. During hardware evaluation in HW-NAS, LUTs are used to calculate the total hardware metrics, e.g. total energy, latency, or on-chip area, based on the stored results. LUT-based methods are less accurate, especially when the communication between crossbar tiles or other hardware blocks in IMC architecture is not considered. Also, LUT-based methods are less scalable, as with the increased search space, the number of required measurements grows combinatorically with the number of parameters. In addition, LUT-based methods are moderately scalable across different neural network models, and require regeneration when transferred to other hardware platforms. The example of LUT-based methods for hardware metrics estimation are shown in ref. [8,96], where LUTs are constructed for specific hardware platforms.

#### *3.4.3 Analytical estimation methods*

These methods imply computing the rough estimates of hardware metrics using mathematical equations. Such a method is fast and highly scalable when the search space is increased. The scalability of this method across different neural network models depends on how similar a new model is to already estimated one. The transferability across hardware platforms also depends on the similarity of the hardware architectures. However, it still is not as accurate as real-time measurements. It also requires the initial estimation of hardware metrics from real-time hardware or circuit-level simulations. There are many frameworks for analytics estimation for specified for a certain type of hardware platforms. For IMC-based hardware, these include DNN+NeuroSim[97], MNSIM[98,99], AIHWKit[100], PUMAsim[51], etc.

#### *3.4.4 Prediction-based methods*

These methods are more accurate than analytical estimation and LUT-based methods. Prediction-based methods are based on Machine Learning (ML) and are trained to use a linear regression or neural network-based approach to predict hardware metrics. This method requires an initial set of hardware parameters and hardware metrics stored in LUTs to train ML models. This method is fast and highly scalable when adding new hyperparameters to the search space. The scalability across neural network models depends on the similarity of the models. Also, it supports differentiable NAS methods. The prediction methods for HW-NAS are discussed in ref.[101-103].

### 3.5 Other HW-NAS Considerations

#### *3.5.1 Sampling in HW-NAS*

Each search strategy and algorithm contains a sampling part, where the neural network models are sampled. In EA- and RL-based optimization frameworks, the network models are sampled before the search. While, in differentiable NAS, the best-performing models are sampled after training a supernet. The most common sampling method is uniform and random- uniform sampling, which is simple and effective[104]. The other methods include Monte-Carlo Sampling, which guarantees good performance and diversity due to the randomness of the sampling process, and the Stein Variational Gradient Descent algorithm with Regularized Diversity (SVGD-RD), which provides a controllable trade-off between the single-model performances and the predictive diversity[105]. More advanced sampling methods include attentive sampling aiming to produce a better Pareto front, such as AttentiveNAS framework[106], and Dynamic Adaptive Sampling[107], where the sampling probability is adjusted according to the hardware constraints.

#### *3.5.2 Methods for Non-differentiable Parameters Relaxation in Differentiable HW-NAS*

One of the main issues in differentiable NAS is the relaxation of non-differentiable parameters. When it comes to HW-NAS and searching for the hardware parameters, this becomes an even more critical issue, as most of the hardware parameters and hardware metrics are non-differentiable. These relaxation methods allow gradient computation over discrete variables. The most common methods include estimated continuous function, REINFORCE algorithm, and application of Gumbel Softmax function using random Gumbel noise in a computation[9].

#### *3.5.3 HW-NAS Flow Optimization*

The main challenge in HW-NAS is search speed and runtime performance. To improve the search speed of HW-NAS, several techniques, including early stopping, hot start, utilization of proxy datasets, and accurate prediction models are used. In early stopping, the change in a loss function is monitored for the first few training iterations instead of training the neural network modes completely, In the Hot Start technique, the search starts from the well-performing efficient network models rather than random ones. In the application of the proxy dataset, small simple datasets are used in the search first, and then the search results are fine-tuned for more complex datasets. To speed up the search, accuracy prediction methods can also be used for accuracy estimation instead of training every sampled network[9].

# 4 State-of-the-Art HW-NAS Frameworks for In-Memory Computing Architectures

## 4.1 Search Space for IMC Architectures

Manually searching for the optimum design for both optimum design and processing in-memory architecture is unrealistic, as a search space becomes huge when adding the architecture parameters[16]. The search space for IMC architectures considering the hardware parameters is illustrated in Fig. 6a. Besides neural network blocks, hyperparameters search and optimized compression techniques, the search space for IMC architectures can be expanded to search for IMC crossbar-related hardware components. Such HW-NAS frameworks are demonstrated in ref.[15], ref.[16], ref.[17] and ref.[67]. The IMC hardware search space considered in these frameworks includes IMC crossbar size, ADC/DAC precision, device precision, and buffer size.

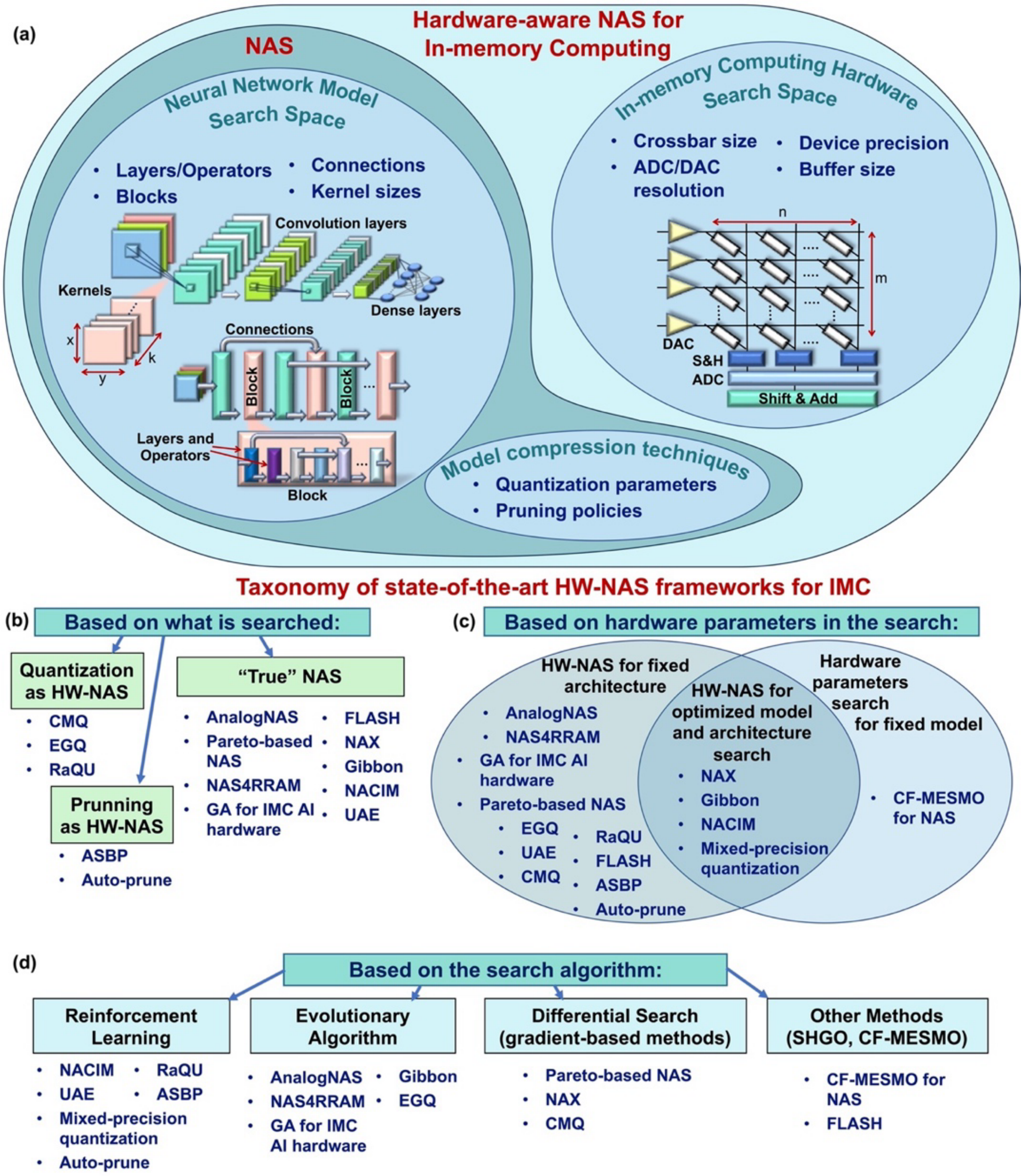

**Figure 6.** (a) Expanding NAS search space for IMC architectures. (b-d) Taxonomy of state-of-the-art HW-NAS frameworks for IMC based on what is searched (b), based on how hardware parameters are included to the search (c), and based on the search algorithm (d).

## 4.2 State-of-the-art HW-NAS approaches for IMC Architectures

Recently, several HW-NAS frameworks for IMC-based neural network architectures have been introduced. Fig. 6b-d illustrates the taxonomy of these frameworks based on the search parameters, included hardware search and search algorithm.

These frameworks are described below and summarized in Table 1. Based on which parameters are searched (Fig. 6b), the HW-NAS methods for IMC architectures can be divided into three main categories: (1) the frameworks containing the "true" NAS searching for the neural network components and hyperparameters, (2) the frameworks where quantization is presented as HW-NAS problem and optimum bit-width is searched considering the hardware feedback, and (3) the frameworks searching for the optimum pruning formulating the problem as HW-NAS.

Based on the consideration of hardware parameters in a search, HW-NAS frameworks for IMC can be divided into three categories (Fig. 6c): (1) frameworks for a fixed IMC architecture optimizing a neural network model for a fixed hardware, (2) frameworks with hardware parameters search for a fixed model optimizing IMC hardware for a certain application, and (3) frameworks for optimum model and architecture search optimizing both neural network model parameters and hardware parameters. In addition, state-of-the-art HW-NAS frameworks can be categorized based on the algorithm used in a search, as illustrated in Fig. 6d.

In Table 1, **Q** and **P** refer to the architectures where quantization precision and optimum pruning policies are searched, while **N** refers to the availability of the neural architecture search (NAS), and **C** shows the availability of the open-source code to replicate the framework. The HW-NAS framework for IMC that can simultaneously prune, quantize and perform NAS in one flow has not been reported yet. The baseline and optimization functions for the frameworks in Table 1 are different, and these frameworks focus on different neural network models and different search strategies. Therefore, comparing the performance and search speed of these frameworks is difficult. It is important to note that the state-of-the-art frameworks for HW-NAS for IMC are mostly designed for different types of CNN, and it is still an open problem to apply HW-NAS techniques to other types of neural network architectures implemented on IMC hardware.

**Table 1.** State-of-the-art HW-NAS frameworks for IMC architectures (**Q** - quantization search, **P** - automated pruning, **N** - NAS, **C** - available open-source code).

| Framework | Q | P | N | Network Model Search Space | Hardware Search Space | Hardware considerations | Algorithm | Hardware Non-idealities | C | Performance gains and outcomes |
|---|---|---|---|---|---|---|---|---|---|---|
| **AnalogNAS**[12] (2023) | - | - | ✓ | Number of blocks, channels, branches, kernel size, widening factor | - | AIHWKit[100] | EA | Device variations, Conductance drift | ✓ | 2% ↑ accuracy<br>4x ↓ time<br>1.2x ↑ energy eff.*[1]<br>(vs ResNet32*[2,3]) |
| **Pareto-based NAS**[14] (2022) | - | - | ✓ | Convolution layer width, depth, expansion ratio | - | DNN + NeuroSim[97] | DS | - | - | Pareto front (accuracy vs latency) |
| **NAS4RRAM** [13](2021) | - | - | ✓ | Layers, output channels (res. blocks) | - | Simulator for RRAM-based accelerator | EA | Device variations (thermal/shot noises, RTN) | - | > 6% ↑ accuracy<br>(vs ResNet32*[3]) |
| **FLASH** [108](2021) | - | - | ✓ | Number of skip connections, cells, layers per cell, channels per layer | - | NeuroSim[97] and BookSim[109] | SHGO | - | - | > 27,729x ↑ speed than RL |
| **UAE**[111] (2021) | ✓ | - | ✓ | Number of channels, filter height/width, weights bit-width (integer/fraction bits) | - | Analytical | RL | Device variations (thermal/shot noises, RTN), Programming Errors | - | 6.3% ↑ accuracy*[3]<br>(vs NACIM[17]), robust to device variations |
| **GA for IMC AI hardware** [90,110](2020) | - | - | ✓ | Number of layers, neurons, channels, activation functions, kernel size | - | Analytical | GA | Device variations (Gaussian), Conductance deviation, Device failure | - | ~ 2x ↑ speed than grid search for small networks,<br>↑↑ accuracy than using NAS*[5] |
| **NAX**[15] (2021) | - | - | ✓ | Kernel size | Crossbar size | GENIEx[112] (non-idealities) | DS | Wire resistances, Source/sink resistances | - | 0.8 % ↑ accuracy<br>17% ↓ EDAP*[4]<br>(vs ResNet20*[3]) |
| **Gibbon** [16](2022) | ✓ | - | ✓ | Number of blocks, output channels, groups (for group conv.), kernel size, weights/activations bit-width | Crossbar size, ADC/DAC resolution, device precision | MNSIM[99] | EA | Device variations | - | 8.4-41.3x ↑ speed,<br>10.7% ↑ accuracy*[3],<br>6.48x ↓ EDP*[6]<br>(vs ref. [13,17,111]) |
| **NACIM** [17](2020) | ✓ | - | ✓ | Network hyperparameters, weights bit-width (integer/fraction bits) | Tile size, buffer size, bandwidth | DNN + NeuroSim[97] | RL | Device variations | - | 3% ↑ accuracy*[3]<br>(vs VGG11),<br>high accuracy with device variations |
| **CF-MESMO for RRAM** [113](2021) | - | - | - | - | Crossbar size, device precision, frequency | DNN + NeuroSim[97] | CF-MESMO | Device variations (thermal/shot noises, RTN) | - | Pareto front and 90.91% ↓ in computation cost<br>(vs NSGA-II) |
| **CMQ**[66] (2022) | ✓ | - | - | Quantization threshold and weights bit-width | - | MINT[114] | DS | Device variations (Gaussian) | - | 2.04% ↑ accuracy *[3] (vs fixed-precision model for ResNet20) |
| **Mixed-precision quantization** [67](2021) | ✓ | - | - | Weights bit-width (total + fraction), inputs bit-width (total + fraction) | ADC precision | PUMAsim[51] | RL | - | - | 4.84x ↓ energy, 3.98x ↓ latency (vs 16-bit LeNet model) |
| **EGQ**[81] (2021) | ✓ | - | - | Weights/activations bit-width | - | DNN + NeuroSim[97] | GA | - | - | 1.2-1.6 ↑ TOPs/W*[7], 5-25% ↓ area*[3] (vs fixed-precision model for VGG8) |
| **RaQU**[80] (2021) | ✓ | - | - | Weights/kernels bit-width | - | Analytical | RL | - | - | 18% ↑ utilization, 3.3% ↑ accuracy*[3] (vs fixed-precision model for ResNet18) |
| **ASBP**[89] (2021) | - | ✓ | - | Bits of weights | - | Analytical | RL | - | - | 79% ↓ energy, 55% ↓ area*[3] (vs unprunned bit model for ResNet18) |
| **Auto-prune** [83](2021) | - | ✓ | - | Weights (pruned unimportant columns) | - | MNSIM[99] | RL | - | - | 9x ↑ area eff., 12x ↑ energy eff.*[3,8] (vs unpruned bit model for VGG16) |

*[1]: energy efficiency, *[2]: hardware implementation of ResNet32 with PCM devices, *[3]: for CIFAR-10, *[4]: EDAP - energy-delay-area product, *[5]: without hardware non-idealities consideration, *[6]: EDP - energy-delay product, *[7]: TOPs/W - energy efficiency, *[8]: area/energy efficiency.

### *4.2.1 NAS Frameworks for IMC Architectures*

In this section, "true" HW-NAS frameworks for IMC architectures are presented and summarized. These frameworks are divided into the frameworks for a fixed IMC architecture and frameworks for the optimization of both a neural networks model and corresponding hardware implementation according to Fig. 6c.

#### Frameworks for a fixed IMC architecture

The frameworks for a fixed architecture are designed to optimize the neural network model for a specific IMC hardware. This is the most widespread method useful for adjusting a neural network model for a specific ready IMC architecture considering hardware constraints.

**AnalogNAS** AnalogNAS is a HW-NAS framework designed for Resnet-like neural network architectures based on PCM devices[12]. It is based on the EA algorithm using Latin Hypercube Sampling (LHS) method. The framework performs optimization setting the hardware simulations to a specific constraint, e.g. particular tile size. EA algorithm searches for the optimum network model $\alpha$ from the search space $S$. The objective function for the search is based on 1-day accuracy $Acc_1(\alpha)$, which determines the accuracy considering conductance drift after 1 day, under the constraints of accuracy variation over one month $AVM(\alpha)$ and number of parameters $\psi(\alpha)$ related to the number of IMC devices required for the implementation. $AVM(\alpha)$ is a difference between 1-day and 1-month accuracy measuring the robustness of an architecture. The problem formulation is the following:

$$
\begin{aligned}
&\max_{\alpha \in S} f = \frac{Acc_1(\alpha)}{\sigma_{Acc_1}(\alpha)} \\
&\text{s.t. } \psi(\alpha) < T_p, \quad AVM(\alpha) < T_{AVM},
\end{aligned}
\tag{2}
$$

where $\sigma_{Acc_1}(\alpha)$ is a standard deviation of $Acc_1(\alpha)$, $T_p$ and $T_{AVM}$ are the thresholds for $\psi(\alpha)$ and $AVM(\alpha)$, respectively. The hardware simulations including the non-idealities of PCM devices are performed in the AIHWKit framework[100].

**Pareto-based NAS** The Pareto front exploration for RRAM architecture via One-Shot NAS is shown in ref.[14]. The search consists of two stages: supernet training and subnet sampling and fine-tuning. The search space in this study includes the convolution layer’s depth, width, and expand ratio (ratio between input and output channel numbers). The Pareto optimization aims to find the trade-off between latency and accuracy. The objective function consists of a weighted summation (with the weight coefficients $\lambda$ and $1 - \lambda$) of the error function $Err(\alpha)$ related to the performance accuracy of the network model $\alpha$ and normalized hardware cost $Cost_{HW}(\alpha)$, e.g. latency:

$$
f = \lambda \times Err(\alpha) + (1 - \lambda) \times Cost_{HW}(\alpha) \tag{3}
$$

The problem is formulated to minimize the hardware cost under the constraint of high accuracy.

**NAS4RRAM** This framework uses EA for optimizing the number of layers and number of output channels for convolution operations for residual blocks in ResNet model implemented on RRAM-based architecture[13]. The framework considers a fixed number of available RRAM cells in an accelerator and includes it as a hardware constraint when searching for the best-performing network that can be deployed to a specific hardware. NAS4RRAM includes hardware non-idealities, such as ADC quantization and noise sources related to RRAM devices including thermal noise and shot noise modeled by Gaussian distribution and Random Telegraph Noise (RTN) modeled by Poisson distribution. The computation cost $C(\alpha)$ is included in the evaluation of the efficiency of the networks as $\boldsymbol{E}[Acc(\alpha)]/C^{\lambda}(\alpha)$, where $\boldsymbol{E}[Acc(\alpha)]$ is an expected prediction accuracy of the network $\alpha$ under hardware non-idealities, $\lambda$ is a parameter controlling the trade-off between $C(\alpha)$ and $Acc(\alpha)$. The computation cost can be represented by energy or latency.

**FLASH** This framework implements training-free NAS using an accuracy predictor based on neural network degree metrics evaluated based on network topology and the number of skip connections for IMC architecture[108]. Skip connections concatenate previous layers’ outputs as the inputs for the next layer. FLASH searches for the optimum number of skip connections, number of cells (blocks), layers within the cell, and number of channels per layer. The search consists of two stages: (1) identifying neural network degree metrics and fine-tuning the accuracy predictor, and (2) searching for the parameters for the best-performing network models using Simplicial Homology Global optimization (SHGO) performing coarse-grained and fine-grained search. The NAS problem is formulated as follows:

$$\max f = \frac{Acc}{A \times T \times E} \tag{4}$$

$$\text{s.t. } Acc \geq Acc_M,\ A \leq A_M,\ T \leq T_M,\ E \leq E_M$$

where $Acc_M$, $A_M$, $T_M$, $E_M$ are accuracy, area, latency and energy constraints. The hardware metrics are determined using NeuroSim[97], BookSim[109] for mesh-based Network-on-Chip (NoC), and analytical models for latency, area, and energy consumption.

**GA for IMC AI hardware** This framework focuses on the HW-NAS for RRAM-based architectures using single- and multi-objective genetic algorithm (GA) based optimization, and studies the effects of RRAM-related hardware non-idealities on the performance of a neural network[90,110]. The search space includes the number of layers, number of neurons in each layer, number of channels for convolution operation, type of activation functions, and convolution kernel size. This study shows that depending on the hardware non-idealities optimum neural network parameters may vary. In multi-objective optimization, the optimization function for EA includes the weighted summation of accuracy and hardware metrics[90]:

$$f = \lambda_{\mathbf{1}} \times Acc + \lambda_{\mathbf{2}} \times P + \lambda_{\mathbf{3}} \times A + \lambda_{\mathbf{4}} \times T, \tag{5}$$

where $\lambda_1$, $\lambda_2$, $\lambda_3$, and $\lambda_4$ are priority coefficients. $P$, $A$, and $T$ are analytically estimated power, area, and latency metrics.

**UAE** This framework uses RL to search for the number of channels, filter height/width, and integer and fraction bit-width quantization for IMC architectures tested for 4-bit RRAM devices[111]. UAE includes hardware non-idealities, such as thermal noise, shot noise, RTN, and programming errors focusing on uncertainty-aware network model search. The hardware metrics are evaluated using LUTs constructed based on ISAAC-like IMC architecture[47].

### Frameworks for optimized model and architecture search

The frameworks in this subsection focus on both neural network model and IMC hardware optimization. This approach is useful to obtain optimum hardware solutions for a particular application, especially at the initial design stages.

**NAX** This framework uses a differentiable search with the over-parametrized network to search for the correlation between RRAM crossbar sizes and kernel sizes and the most hardware-efficient combinations of them[15]. The framework considers the crossbar non-idealities including wire and source/sink resistances modeled using GENIEx[112]. The over-parameterized network training involves two-step training of weight parameters and then architecture parameters while weight parameters are frozen. The hardware metrics are estimated via LUTs with latency and energy parameters. The loss function $L$ for differentiable search is expressed as a weighted summation

$$L = L_{CE} + \lambda_1 \left||w|\right|_2^2 + \lambda_2 \boldsymbol{E}[T] + \lambda_3 \boldsymbol{E}[E], \tag{6}$$

where $L_{CE}$ is a cross-entropy loss, $\lambda_1 \left||w|\right|_2^2$ is weight decay, and weights $\lambda_1$, $\lambda_2$ and $\lambda_3$ control the trade-off between accuracy, expected energy $\boldsymbol{E}[E]$ and expected latency $\boldsymbol{E}[T]$.

**Gibbon** This framework is based on EA with adaptive parameter priority considering energy-delay-product (EDP), area, and accuracy, and allowing the change of the search priority for IMC architectures[16]. In addition, Gibbon uses one Recurrent Neural Network (RNN) based predictor for accuracy and hardware performance. Compared to the other state-of-the-art frameworks for IMC architectures, Gibbon has one of the largest search spaces, which includes the number of blocks, number of output channels, kernel size, and number of groups for group convolutions. In addition, it searches for the optimum quantization of weights and activations, and various hardware parameters, including crossbar size, ADC/DAC resolutions, and optimum device precision. The hardware parameters estimation is performed using MNSIM simulator[99].

**NACIM** This is a co-exploration framework of device, circuit, and architecture parameters for IMC-based neural network architectures[17]. The framework uses RL-based optimization for optimizing the hardware efficiency via quantization, and considers device variations to ensure robust neural network architectures. NACIM optimizes neural network parameters, quantization bit-widths for integer and fraction parts, tile size, buffer size and bandwidth, and uses DNN+NeuroSim for the evaluation of the hardware metrics, such as latency, energy, and area.

### *4.2.2 Frameworks for hardware parameters search for a fixed model*

Most IMC-related works focus on hardware parameters optimization on a device, circuit, or architecture level. In this review, we highlight the study in ref.[113] implementing a search algorithm for hardware optimization rather than optimizing the design manually or using brute force approaches.

**CF-MESMO for RRAM** The other Pareto-front exploration for RRAM-based IMC architecture is illustrated in ref.[113]. Rather than performing NAS, this framework search only for the most optimum hardware parameters, e.g. crossbar size and cell resolution, and formulates Pareto-fronts for accuracy, energy, area, and latency versus hardware parameters for a fixed ResNet20 neural network implementation on IMC hardware. The algorithm used for the search Continuous-Fidelity Max-value Entropy Search for Multi-Objective Optimization (CF- MESMO) proposed in the same work[113]. CF- MESMO converges faster than NSGA-II for multi-objective optimization and achieves a 90.91% reduction in computation cost.

### *4.2.3 Quantization as HW-NAS Problem*

This section illustrates the example of the frameworks viewing quantization as a part of HW-NAS searching for the most optimum bit-widths for integer and fractional bits in the weights, inputs, and/or activations.

**CMQ** CMQ is a differentiable NAS framework for crossbar-aware mixed precision quantization scheme to search for the optimum for RRAM-based neural network implementation[66]. It introduces the group quantization strategy, where convolution filters are divided into different groups allocated to independent quantizers. This approach dynamically adjusts group size according to the crossbar size. After diving the weights into the groups, CMQ focuses on mixed-precision search flow for each group of weights. The search space consists of the quantization threshold $a$ and bit-width $b$. The differential approach based on the super-network is used for the search, and the super-network is trained using SGD. To relax non-differentiable discrete parameters $a$ and $b$ for backpropagation training, the Gumble Softmax method is used. After training, the best networks are sampled.

The problem is formulated considering the hardware constraints. The loss function for the search contains the basic loss function and resource compression rate evaluated with respect to 32-bit floating point operation[66]. The resource compression is computed based on the area estimations considering the RRAM array, ADCs, and Shift-and-Add operations. CMQ follows the analytical approach in hardware parameters estimation based on the MINT architecture[114], which in turn is modeled using CACTI[115] assuming ISAAC architecture[47]. The system is evaluated considering $TaO_x$ RRAM devices. This method slightly improves the inference accuracy, while achieving up to 93% of the resource-saving compared to the full precision model. The average precision of the most hardware-efficient architecture is 1.4 bits.

**Mixed-precision quantization framework** In ref.[67], the automated mixed-precision quantization including weights quantization, input quantization, and partial sum quantization using deep reinforcement learning is shown. The action space in the RL flow area is defined as quantization configuration, which includes total bit-width quantization and quantization for fractional parts for weights and inputs and precision of ADC for partial sums. As ADC precision is included to the search, this framework also focuses on optimizing both quantization policies and IMC hardware. The network is quantized layer by layer, and the reward function is defined based on accuracy, power, and latency. The RL reward is defined considering the hardware cost of the quantization scheme $Cost_{HW}$ and the thresholded accuracy cost $Th(Cost_{Acc})$:

$$Reward = -Th(Cost_{Acc}) - Cost_{HW}, \tag{7}$$

where $Th(\cdot)$ is a threshold function, and $Cost_{Acc}$ is defined by the difference between cross-entropy losses of the quantized and full precision models. The hardware cost is approximated based on the bit widths of ADC ($r_{ADC}$), inputs ($r_{in}$), and weights ($r_w$) relative to the full-precision bit width $r_f$ for each layer $i$:

$$Cost_{HW} = \sum_i a^{r^i_{ADC}} \left( f^i_{in} \frac{r^i_{in}}{r_f} + f^i_w \frac{r^i_w}{r_f} \right), \tag{8}$$

where $f^i_{in}$ and $f^i_w$ are the fractions of the number of inputs/weights in layer $i$ over the total number of inputs/weights. The hardware metrics and RRAM-based accelerator behavior are simulated using PUMAsim for memory and communication combined with a functional PyTorch simulator for MVM, tiling, and bit-slicing.

**EGQ** The EGQ framework focuses on layer-wise optimization of weights and activation bit-width of an IMC architecture for CNN using genetic algorithm[81]. The layer-wise dynamic energy consumption is predicted based on the number of ADC access. In the genetic algorithm, the bit-width options for each layer are sampled randomly, then the good candidates are used to form the new set of candidates. The final bit widths are determined by greedy search fine-tuning. The fitness function in EA for EGQ is represented as a weighted summation of the compression ratios of weight $CR_W$, activation function $CR_A$, and number of ADC access $CR_{ADC}$:

$$f = \lambda_1 \times CR_W + \lambda_2 \times CR_A + \lambda_3 \times CR_{ADC} + \lambda_4 \times Acc, \tag{9}$$

where $\lambda_1$, $\lambda_2$, $\lambda_3$, and $\lambda_4$ are the weighting factors, and $Acc$ is a performance accuracy. The hardware parameters are evaluated using modified DNN + NeuroSim framework[97] accommodating flexible bit-width via layer-wise quantization.

**RaQu** RaQu is a framework for automatic high-utilization array-aware CNN quantization and mapping for general-purpose RRAM accelerator[80]. It includes two-stage learning and array-aware grouping adjusting the weight bit-width inside the layer based on the RRAM array size. The framework uses a two-stage RL approach: (1) layer-wise stage to find the low-precision network with the highest accuracy under resource constraints and (2) fine-grained search to tune the bit-width in multiple groups in a single layer considering hardware utilization. The RL reward depends only on accuracy in the first layer-wise stage, and on both hardware utilization $U$ and accuracy $Acc$ in the second stage:

$$Reward = \lambda_1 \times Acc + \lambda_2 \times U, \tag{10}$$

where $U$ depends on the kernel sizes, input channels, number of layers, groups in each layer, processing elements (PEs) occupied by each layer, and arrays per PE.

#### *4.2.4 Pruning as HW-NAS Problem in IMC Architectures*

This section shows two examples of frameworks, where pruning can be viewed as a part of HW-NAS, and RL-based search is used to automatically prune unimportant weights or bits of weights in IMC architectures.

**ASBP** In ref.[89], the automated RL-based structured bit-pruning design with deep deterministic gradient policy is shown. ASBP prunes bits of a weight split into different crossbars and avoids zero-value crossbars when mapping RRAM-based accelerators. ASBP divides the weight matrix into sub-matrices assigned to different crossbars, which can be uniformly pruned. Then, the bits of the same crossbar are pruned while updating the other weight bits during the training. Finally, the network model is deployed to the crossbars avoiding zero-value bits of weights. The RL reward function includes accuracy $Acc$ and bit-pruning rate $r_p$:

$$Reward = r_p^{\lambda_1} \times Acc^{\lambda_2/Acc}, \tag{11}$$

where $\lambda_1$ and $\lambda_2$ are tunable parameters denoting the trade-off between bit pruning rate and accuracy. ASBP allows saving 79% of energy consumption and 54% of area.

**AUTO-PRUNE** The AUTO-PRUNE framework uses an RL-based approach to automatically prune considering direct feedback from hardware and resource constraints to minimize the number of crossbars[83]. AUTO-PRUNE first prunes each layer using RL deciding on the optimum pruning policy, and then the models are compressed layer-wise given the layer sparsity pruning column vectors. The reward function for RL considers the accuracy $Acc$ and compression rate $r_c$:

$$Reward = \left( 1 - \frac{1}{r_c} \right)^{\lambda_1} \times Acc, \tag{12}$$

where the $r$ is a ratio of the number of occupied crossbars without pruning to the number of crossbars under the current pruning policy, and $\lambda_1$ is a scaling factor. The hardware feedback is obtained from the MNSIM simulator[98]. Auto-prune achieves a 3.3x compression rate, 3.1x and 3.3x area, and energy efficiency.

# 5 Open Problems, Challenges, Recommendations, and Takeaways

## 5.1 Open Problems and Challenges in HW-NAS for IMC

The roadmap for HW-NAS for IMC architectures including state-of-the-art frameworks, open problems, and future development is illustrated in Fig. 7. One of the main challenges in HW-NAS for IMC architectures is the lack of a unified framework searching for both neural network design parameters and hardware parameters and in turn lack of the benchmarking of the existing methods. According to Table 1 showing the state-of-the-art HW-NAS framework for IMC architectures, different frameworks focus on different hardware implementations and parameters, and also different neural network designs. Moreover, most of the frameworks focus only on specific issues without considering various HW aspects, e.g. studying the correlation between crossbar size and convolution kernel sizes as in NAX[15]. In addition, none of the reported HW-NAS frameworks for IMC can prune, quantize and perform NAS in one flow. Combining these three optimizations in a single framework and optimizing a search time for such a large search space is an open challenge for IMC architectures. One example of a similar existing framework is APQ targeting constrained NAS problem but for a digital neural network accelerator[8].

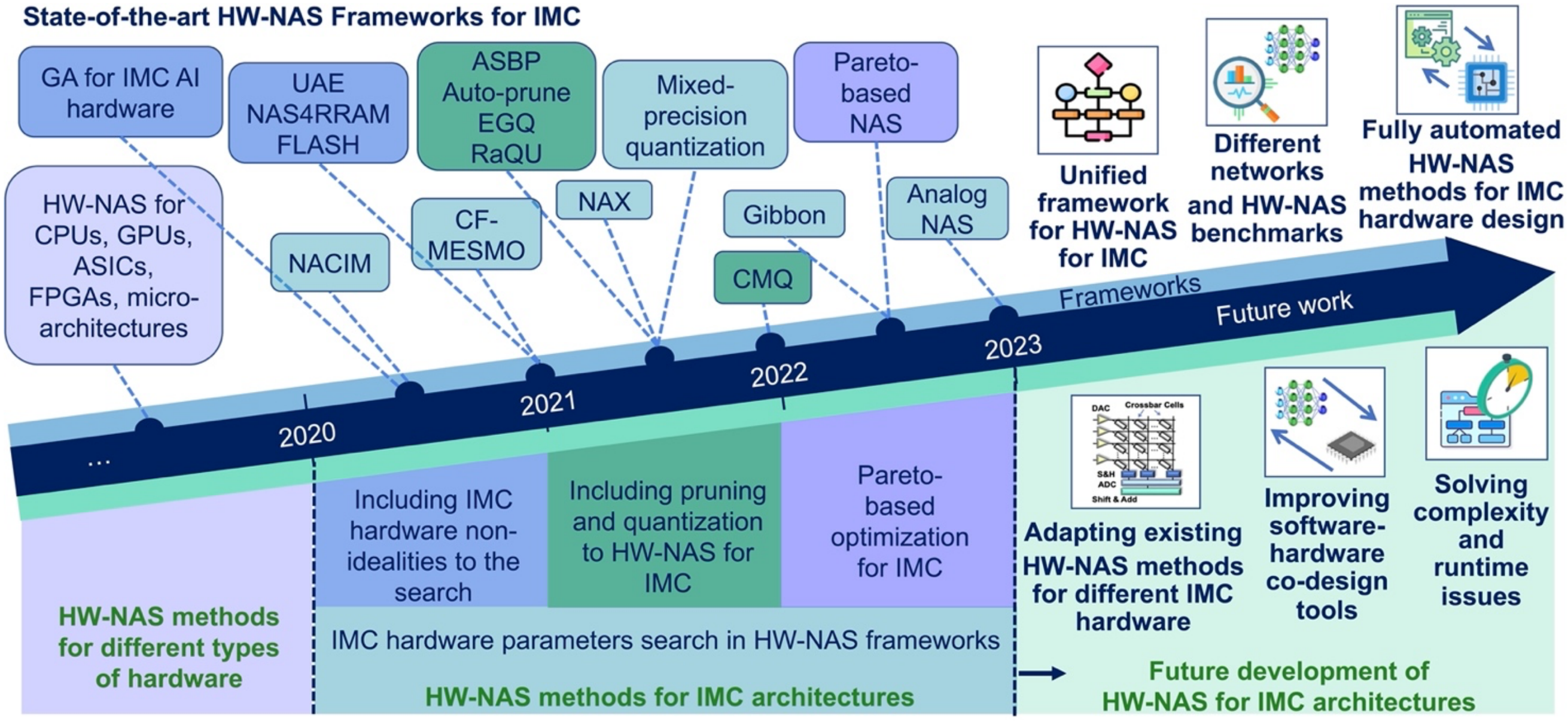

**Figure 7.** Roadmap for HW-NAS for IMC architectures.

As different frameworks focus on different neural network models, a fair comparison between the methods for HW-NAS for IMC is not possible, which leads to a lack of benchmarking of various HW-NAS techniques and search strategies. For the end user, it is still challenging to understand, which search algorithm will perform better, what is a possible speed-up provided by certain algorithms, and what techniques of HW-NAS are the most efficient for IMC applications. There is a lack of quantitative comparison of HW-NAS methods, especially considering various hardware parameters in the search.

Moreover, state-of-the-art HW-NAS frameworks for IMC architectures focus on different types of CNNs mostly for computer vision applications, e.g. ResNet or VGG. However, there are a lot of other neural network types, where HW-NAS approach for IMC architectures has not been applied yet, such as transformer-based networks[116] or graph networks[117]. There are open challenges related to hardware-software co-design of such models and IMC architectures for various applications, e.g. biomedical tasks[118], language processing[119], or recommender systems[91].

In addition to the lack of HW-NAS frameworks for IMC focusing on diverse neural network models, the same applies to HW-NAS benchmarks. In NAS, benchmarks are the datasets describing the accuracy of all the sampled architectures in a certain search space[120]. NAS benchmarks are important to ensure reproducibility of the experiments and comparison of different methods and algorithms avoiding extensive computations when generating a search space. These include NAS-Bench-101[121] , NAS-Bench-201[122], NAS-Bench-360[123], etc. It is also important to extend such benchmarks to the hardware domain. For example, HW-NAS benchmarks, including energy and latency, for different types of edge devices, e.g. mobile devices, ASIC and FPGA, have been demonstrated in ref.[96] . HW-NAS benchmark for IMC architectures is still an open problem, which is essential to be addressed for further development of HW-NAS algorithms for IMC applications.

The other challenge is that the many existing frameworks for HW-NAS focus on the particular standard mixed-signal IMC

architecture, as in ref.[14,17,81,108]. This is due to the availability of open-source frameworks for hardware evaluation, such as DNN + NeuroSim[97]. However, there are a lot of other IMC architectures, where different design parameters, devices, and technologies are used. The main issue is the adaptation of state-of-the-art HW-NAS frameworks for the other IMC hardware architectures without implementing the frameworks from scratch.

In addition, more development is required in hardware-software co-design techniques and transferring the neural network model from software to hardware including the techniques to speed up the hardware simulation. Even though most HW-NAS frameworks for IMC use software-level simulations, e.g. Python or C++, to approximate and speed up the simulations of circuits and architectures, e.g. SPICE-level simulations, the further development and improvements in hardware-software co-design frameworks are required[7]. Moreover, hardware-software co-design also includes IMC-related compiler optimizations, which can translate deep-learning operations to IMC-friendly hardware implementations.

Moreover, the complexity and runtime issues of the search algorithms should be addressed. Even though there are various methods to speed up HW-NAS, the architecture search is still complex and slow, especially when a lot of search parameters are considered. Moreover, the complexity of HW-NAS increases even further when IMC hardware search space is considered. In most of the search strategies, except the differentiable search, the search time and search space increase exponentially with the number of search parameters.

Finally, the step further is to create fully automated NAS methods capable of constructing new deep learning operations and algorithms suitable for IMC with minimal human design. One such approach for general ML algorithms and neural networks is illustrated by AutoML-Zero[124], which automatically searches for the whole ML algorithm, including a model, optimization procedures, and initialization techniques, with minimum restriction on the form and only simple mathematical operations. Such algorithms aim to reduce human intervention in the design and allow constructing of an algorithm and neural network model without predefined complex building blocks, which can adapt to different tasks. Adding IMC-awareness to such methods is a step forward in fully automating IMC-based neural network hardware design.

## 5.2 Problem formulation and Search Strategies related recommendations

The selection of a HW-NAS problem formulation method depends on the objectives of the search. As shown in Fig. 3, there are four main methods for problem formulation. Two-Stage methods are suitable for deploying well-performing models to a specific hardware or getting a sub-model from an existing model followed by a specific hardware deployment. Constrained optimization is useful for the case of specified hardware constraints or designing a neural network model for a specific hardware platform. Scalarization methods are useful when setting up the priority of a certain objective function. The Pareto-based Optimization is useful for finding the trade-off between the performance metrics and hardware metrics.

There are three main well-performing search strategies used for HW-NAS (Fig. 4): RL, EA, and DS (or gradient-based methods). RL and EA can produce good results, however, they are slow and not scalable. The search space and search time required for RL and EA increase exponentially with the number of searched hyperparameters. This problem is addressed by DS, which is scalable and faster than RL and EA. Therefore, DS is useful for a large search space with many parameters. However, it is important to consider the gradient estimation techniques for non-differentiable parameters.

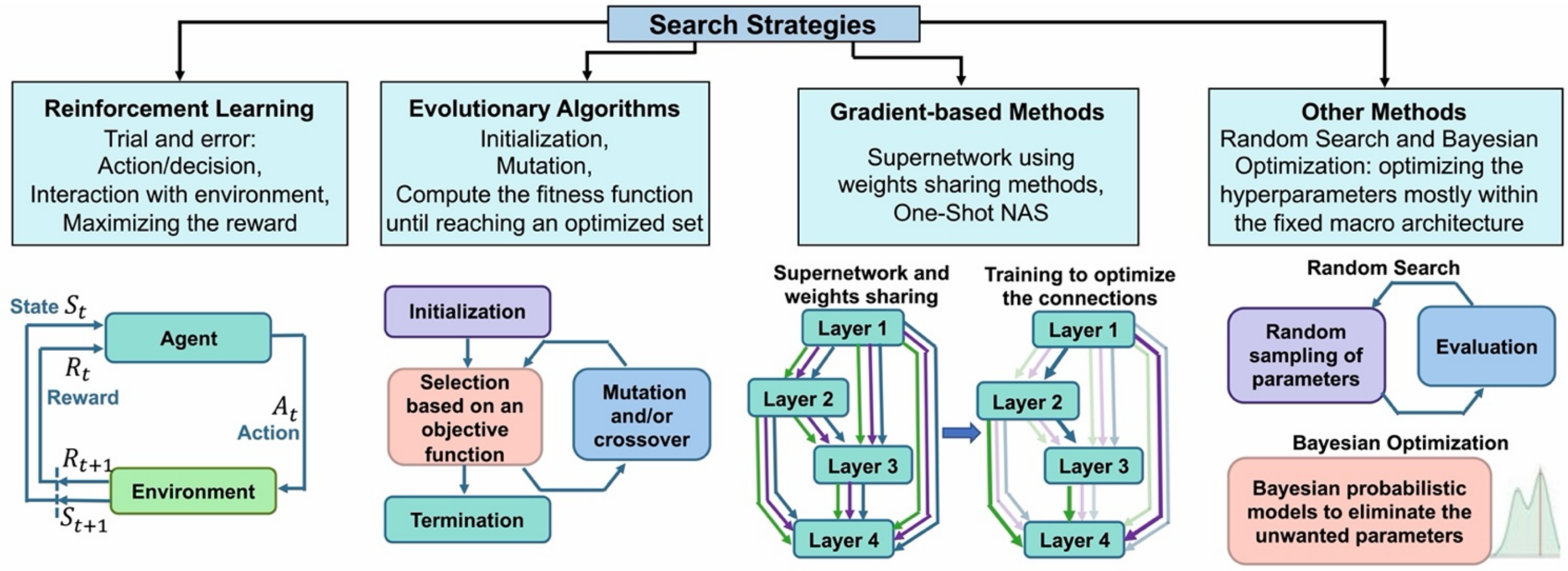

| | Reinforcement Learning | Evolutionary Algorithms | Gradient-based Methods | Other Methods |
| --- | --- | --- | --- | --- |
| Search Space: | Discrete | Discrete | Differentiable | Discrete |
| Speed: | Slow | Average | Fast | Slow |
| Computational demand: | High | Average | Low | High |
| Memory requirements: | Small | Small | Large | Small |
| Scalability[*1]: | Not Scalable | Not Scalable[*2] | Scalable[*3] | Not Scalable[*2] |

[*1]: refers to time complexity increasing with a search space, [*2]: can be used with a supernetwork search space, [*3]: search time does not increase exponentially with a search space size

**Figure 4.** Search strategies in HW-NAS: algorithms used in a search.

## 5.3 Considering IMC Hardware Parameters in the Search: Two-Stage Optimization vs Joint Optimization

As shown in Fig. 6c, the HW-NAS can be divided into the search of an optimized model for a specific hardware architecture taking hardware constraints into account, and co-optimization of a neural network model and hardware parameters. The second is useful when designing IMC hardware for a specific application, especially when hardware efficiency is critical. As illustrated in Table 1, only a few HW-NAS frameworks for IMC include hardware parameters in the search and perform hardware-software co-optimization. While the hardware parameters search can help to design a more efficient hardware implementation of an IMC architecture. To include IMC hardware parameters in the search, there are two possible scenarios of HW-NAS frameworks: two-stage optimization and joint optimization. Comparing it to the problem formulation techniques of HW-NAS shown in Fig. 3, Two-stage Optimization falls into the category of Two-State Methods, while Joint Optimization refers to the rest of the HW-NAS problem formulation methods.

In the Two-stage Optimization, a neural network model search space and hardware search space are separated. After defining the neural network model search space, the set of networks is sampled followed by HW-NAS to select a set of models with high-performance accuracy using a certain search algorithm. When best-performing networks are selected, this set of networks is passed to the second stage of optimization. In the second optimization stage, the optimum hardware parameters are searched from the set of sampled hardware parameters. Finally, the second search stage outputs the optimum neural network model(s) and optimum hardware parameters.

In Joint Optimization, a large joint search space consisting of neural network models and hardware parameters is sampled to create a set of random neural network models. Then, HW-NAS is performed searching for the optimum neural network model and hardware parameters simultaneously. Both performance accuracy and hardware metrics are used to evaluate the performance sampled networks and find the most optimum design.

Two-stage optimization can simplify the search, as the best-performing models are selected in the first stage only based on performance accuracy. This makes the search space smaller in the second stage, where hardware parameters are selected. However, this approach can lead to local optimization and might not explore the search space fully. In Joint Optimization, the search space is large, which can make the search slower and more complex. However, it also allows the selection of the best-performing models considering design parameters and has more probability to reach the global solution. Also, as it is shown in ref.[15], there is a correlation between the hardware parameters and performance accuracy. In addition, the problem formulation methods and end goal of HW-NAS should be considered when selecting the methods to add the hardware parameters to the search.

## 5.4 Hardware evaluation frameworks

The frameworks for HW-NAS require the estimation of the hardware metrics, even when not searching for the hardware parameters. Several open-source hardware estimation frameworks can be used to estimate hardware metrics for standard IMC architecture, such as DNN+NeuroSim[97] and PUMAsim[51]. Both frameworks allow setting up of several computation cores (crossbars) and architecture-related parameters. NeuroSim also includes several hardware non-idealities and precision parameters. In addition, adding hardware non-idealities and noise effects to the search framework is an essential step toward developing highly effective surrogate models, as they can affect the performance accuracy and hardware metrics, and also can be compensated by the selected neural network model parameters[15,90,110]. One of the open-source frameworks that can be used for IMC hardware non-idealities simulations is GENIEx[112]. For the non-standard designs, there is still a lack of open-source frameworks, so designers are still required to create custom hardware evaluation frameworks for non-trivial IMC architecture or customize the existing ones. This challenge can be addressed by developing a framework generating IMC hardware description automatically from a neural network model.

## 5.5 Mapping DNN model to IMC hardware

The other drawback of state-of-the-art HW-NAS models for IMC is the lack of consideration of mapping techniques of ML model to the IMC hardware optimizing the dataflow. In addition to the several layers of the hierarchy of the IMC architecture, including PEs, CEs, and tiles (Fig. 1), which should be considered for efficient mapping, the IMC accelerator is also connected to the external memory and cache system. Fig. 8 illustrates the connection of an IMC accelerator to the external memory and CPU. Global registers, SRAM global buffer, cache, and DRAM are used for storing and fetching inputs, outputs, and neural network weights (in the case of larger DNNs when all the layers cannot fit into the accelerator PEs). Some IMC systems can also have a local cache, e.g. RIMAC IMC accelerator contains a local analog cache to reduce the overhead of ADCs and DACs[53]. The benefits of IMC, e.g. energy efficiency and low latency, can fully be exploited only if the datapath and data mapping to the external memory are optimized[125].

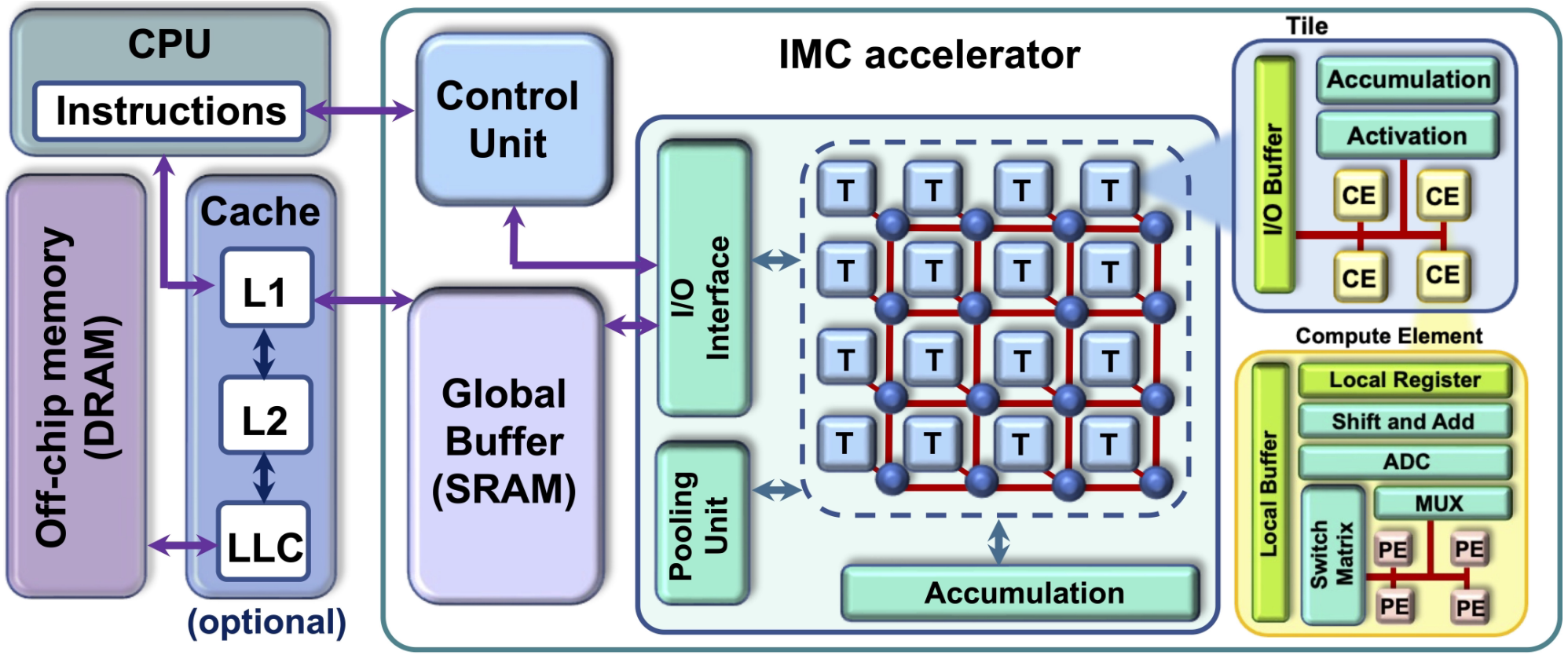

**Figure 8.** Integration of IMC accelerator with traditional system components (CPU, off-chip memory and cache).

Depending on the workloads and types of layers, the optimum mapping varies. For example, there are several ways to map the convolution layer to the crossbar including dense and sparse mapping[86]. However, depth-wise separable convolution layers should be converted to a dense layer form, which yields to highly inefficient performance[126]. Moreover, Mapping of neural network layers to PEs, CEs, and tiles is considered in the existing IMC hardware simulators. Design Space Exploration framework shown in ref.[86] supports different types of mapping and investigates its effects on the RRAM-based IMC architecture performance. While NeuroSim-[97] and AIHWKit-[100] based HW-NAS frameworks also consider the mapping to the real hardware models and NeuroSim even performs the optimization of hardware utilization, the types of supported layers are still limited and the hardware architecture is fixed.

In contrast, the optimization of the data movement from/to the external memory, fetching/storing inputs and outputs considering different levels of the external memory hierarchy is rarely considered in the existing frameworks[125]. The trade-off between the global buffer or cache sizes and the data movement time affects IMC hardware efficiency. Spatial and temporal data reuse can also reduce latency and improve energy efficiency. Therefore, mapping ML and neural network models to IMC hardware considering the datapath and external memory based on the workloads is a separate optimization problem. One of the existing frameworks that can be used for these purposes is ZigZag[127], which aims to optimize even and uneven mapping to large balanced and unbalanced memory hierarchy design space and is suitable for IMC hardware accelerators, as shown in ref.[125].

## 5.6 HW-NAS and IMC co-optimization

Fig. 9 illustrates where HW-NAS stands in the overall hardware-software co-design optimization flow. Currently available HW-NAS frameworks for IMC applications mostly cover device-, circuit-, and algorithm-related optimizations. However, to design the optimized IMC hardware, the architecture- and system-level design should also be optimized. Therefore, it is important to combine HW-NAS with other optimization techniques. In most state-of-the-art HW-NAS optimization frameworks, the architecture is fixed, including mapping and communication between tiles. However, architecture-related details in IMC architectures should also be optimized. For example, effective on-chip communication and the optimized interconnect choice are critical for IMC hardware[50].

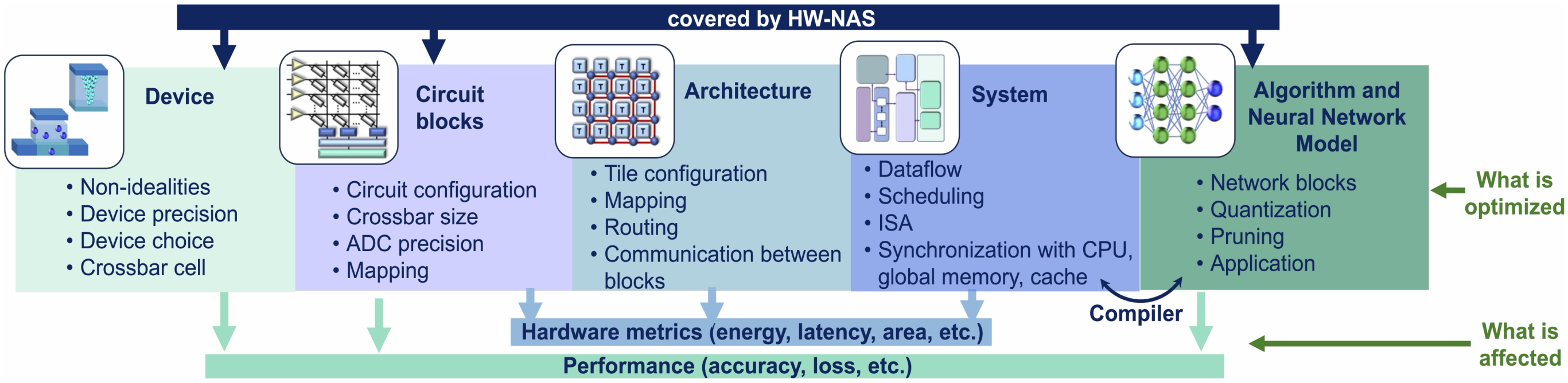

**Figure 9.** Hardware-software co-design flow covering devices, circuit, architecture, system and algorithm related optimizations.

Moreover, the system-level design is the part responsible for translating the algorithm to the hardware, which also requires optimization. From the programming perspective, there are various high-level hardware-software co-design concepts requiring design and optimization, including communication of IMC accelerator with CPU, programming commands/instructions, issues with shared off-chip memory, and automated scheduling. These challenges related to accelerator programming are rarely considered by IMC hardware designers, even though there are a lot of design aspects to optimize[128].

In most cases, IMC accelerators are not used as a standalone system and are usually considered as co-processors which need to communicate with the host CPU. This requires the control/instruction units on both sides, CPU and IMC accelerator, and extending Instruction Set Architecture (ISA). ISA is an abstraction of hardware-software interface defining the main hardware operations and control commands, which is a key to support the implementation of different algorithms on hardware[129], including mapping different types of the neural networks to IMC hardware. Creating ISA and optimizing the programming of an IMC architecture using high-level languages is important for IMC architectures[130]. Hardware compilers and automated translation of the software commands to hardware implementation are also open challenges for IMC architectures. In ref.[130], the ISA for the automatic transfer of multiple data streams based on programmable memory access patterns for an SRAM-based IMC architecture is shown.

Moreover, often external DRAM should be shared between the CPU and IMC accelerator to support storage of large models and large tensors that do not fit on on-chip memories. This brings the other design issues to consider and optimize, including data sharing, virtual address translation (to translate the memory address used by IMC architecture to the global DRAM address), and cache coherence (if the IMC accelerator shares to the cache with CPU). Also, as swapping and re-loading neural network weights to IMC architecture can reintroduce data movement issues, it can be more practical to split the large network models between the CPU and weight-stationary IMC architecture when it does not fit an IMC accelerator. This may require additional optimization. The other optimization challenge is the automated runtime scheduling of IMC tasks[128]. Therefore, the consideration of the higher-level programming perspective automating and simplifying the translation of the software algorithms to hardware is the next optimization step in IMC hardware accelerators for ML and neural network applications.

In general, it is crucial to combine HW-NAS with other optimization techniques to design efficient IMC hardware for AI and ML applications.

# 6 Conclusion

This paper provides an extensive review of HW-NAS for IMC architectures considering general HW-NAS techniques and specific frameworks for HW-NAS for IMC. In addition, state-of-the-art HW-NAS frameworks for IMC are compared and summarized. The open problems of HW-NAS for IMC have been identified, including the lack of a unified framework, hardware-software co-design tools, the adaptation of the existing frameworks for non-standard IMC architectures, and solving the complexity and runtime issues. We also summarize the design suggestions and recommendations about problem formulation techniques, search strategies, adding hardware parameters to the search and hardware estimation frameworks, and the importance of mapping consideration in HW-NAS for IMC architecture design. In addition, we illustrate where HW-NAS stands in overall hardware-software co-design flow, and highlight the importance of combining it with the other optimization techniques covering

architecture- and system-level design aspects.

## Key points

- HW-NAS for IMC can be used for both: optimizing deep learning models for a specific IMC hardware, and co-optimizing a model and hardware design searching for the most efficient implementation.
- In HW-NAS, it is important to define a search space, select an appropriate problem formulation technique and consider the trade-off of the performance, search speed, computation demands, and scalability when selecting a search strategy, and hardware evaluation technique.
- In addition to neural network model hyperparameters and quantization and pruning policies, HW-NAS for IMC

can include the circuit- and architecture-level hardware parameters in a search.

- Main challenges in HW-NAS for IMC include a lack of unified framework supporting different types of neural network models and different IMC hardware architectures, HW-NAS benchmarks, and efficient software-hardware co-design techniques and tools.
- HW-NAS is an efficient tool in hardware-software co-design, and it can be further combined with the other architecture- and system-level optimization techniques to design efficient IMC hardware for deep learning accelerators.
- The next step forward is to create fully automated NAS methods capable of constructing new deep learning operations and algorithms suitable for IMC with minimal human design.

# Short summary

The article presents an in-depth review of Hardware-Aware Neural Architecture (HW-NAS) Search for In-memory Computing (IMC) applications providing an overview of HW-NAS methodologies, taxonomy of state-of-the-art frameworks, areas of ongoing research, unresolved issues, recommendations and roadmap for HW-NAS for IMC.